\documentclass[12pt]{article}

\usepackage{arxiv}
\usepackage[utf8]{inputenc} 
\usepackage[T1]{fontenc}    
\usepackage[colorlinks=true, allcolors=blue]{hyperref}       
\usepackage{bookmark}
\usepackage{url}            
\usepackage{booktabs}       
\usepackage{nicefrac}       
\usepackage{microtype}      
\usepackage{lipsum}
\usepackage{graphicx}
\usepackage{tikz}
\usetikzlibrary{positioning, decorations.pathreplacing, fit}
\usepackage{amsmath}
\usepackage{amssymb}
\usepackage{amsfonts,amsthm}
\usepackage{enumitem}
\theoremstyle{plain}
\newtheorem{proposition}{Proposition}

\theoremstyle{remark}

\usepackage{mathtools}
\usepackage{cancel}
\usepackage{bm}
\usepackage{array}
\usepackage{natbib}
\usepackage{colortbl}
\usepackage{float}
\usepackage{xcolor}
\usepackage{todonotes}
\usepackage{svg}
\usepackage{setspace}
\usepackage{pgfplots}
\usepackage{subcaption}
\usepackage{siunitx}
\usepackage{adjustbox}
\usepackage{caption}
\usepackage{algorithm}
\usepackage{algpseudocode}
\usepackage{orcidlink}
\usepackage{chngcntr}
\usepackage[stable]{footmisc}
\graphicspath{ {./img/} }
\makeatletter
\renewcommand\subsubsection{\@startsection{subsubsection}{3}{\z@}%
  {-3.25ex\@plus -1ex \@minus -.2ex}%
  {1.5ex \@plus .2ex}%
  {\normalfont\normalsize\bfseries}}
\makeatother

\newcommand{\X}{\mathbf{X}}
\newcommand{\etab}{\bm{\eta}}
\newcommand{\betab}{\bm{\beta}}
\newcommand{\gammab}{\bm{\gamma}}
\newcommand{\mub}{\bm{\mu}}
\newcommand{\thetab}{\bm{\theta}}
\newcommand{\A}{\mathbf{A}}
\newcommand{\V}{\mathbf{V}}
\newcommand{\Hm}{\mathbf{H}}
\newcommand{\PL}{\tilde f}
\newcommand{\fslab}{f_{\mathrm{slab}}}
\newcommand{\N}{\mathcal{N}}

\newcommand{\PLM}{PL-MoMS}
\newcommand{\EXM}{Exact-MoMS}
\newcommand{\DMHM}{DMH-MoMS}
\newcommand{\COREM}{CoRe-MoMS}
\newcommand{\GHW}{\mathrm{GHW}}

\definecolor{goldenrod}{HTML}{DAA520}

\newcommand{\zenodorepo}{\href{https://doi.org/10.5281/zenodo.23667837}{10.5281/zenodo.23667837}} 

\title{Bayesian Variable Selection in Discrete Markov Random Fields via Coordinate Rescaling of MoMS Samplers}

\author{
Giuseppe Arena \\
 Department of Psychology\\
 University of Amsterdam\\
 \texttt{g.arena@uva.nl} \\
 \And
Maarten Marsman \\
 Department of Psychology\\
 University of Amsterdam\\
 \texttt{m.marsman@uva.nl} \\
}

\begin{document}
\maketitle
\vspace{-1em}
\begin{center}
\textbf{This manuscript has not yet been peer-reviewed.} 
\end{center}
\vspace{-0.5em}
\correspondence{Giuseppe Arena\orcidlink{0000-0001-5204-3326}, Department of Psychology, University of Amsterdam -- Nieuwe Achtergracht 129-B, PO Box 15906, 1001 NK Amsterdam, The Netherlands -- E-mail:  \texttt{g.arena@uva.nl}. }
\vspace{-0.75em}
\begin{abstract}
In discrete Markov random fields, Bayesian edge selection is commonly carried out with spike-and-slab samplers in which the intractable likelihood is replaced by the pseudo-likelihood. We show that this replacement overstates the evidence for edges, because the pseudo-posterior is too concentrated, and that this overstatement does not vanish as the sample size grows. We propose the coordinate-rescaled mixture-of-mutually-singular-distributions sampler (\COREM), which places the spike-and-slab prior on rescaled coordinates, in which the curvature of the pseudo-likelihood approximates that of the full likelihood. The rescaling matrix is computed once before sampling, using Monte Carlo simulations from the fitted model. We illustrate the sampler on a running example in which the exact posterior is available, and we compare \COREM\ and the pseudo-likelihood sampler with a full-likelihood reference in a simulation study with networks of up to $20$ variables and in an application to the $21$ items of the Beck Depression Inventory-II.
\end{abstract}

\clearpage 

\section{Introduction}
\label{sec:introduction}

Graphical models have become popular in psychology and psychometrics, where observed variables, such as symptoms of mental disorders and responses to questionnaire items, are increasingly studied as networks \citep{Borsboom2008,CramerEtAl_2010_BBS,vanderMaas2006,Cramer2012,Dalege2016}. Such networks are commonly described by Markov random fields (MRFs), undirected graphical models in which the edges of a graph encode the conditional dependence between variables: two variables are conditionally independent given the others when no edge connects them \citep{Besag1974,Kindermann1980,lauritzen1996}. Three MRFs are typically used: the Gaussian graphical model for continuous variables \citep{Dempster_1972,lauritzen1996}, the Ising model for binary variables \citep{Ising1925}, and the ordinal MRF for ordinal variables \citep{SuggalaEtAl_2017_OrdinalTale,Marsman2025}. Because most psychological variables are discrete, network analysis in psychology often relies on the Ising model and the ordinal MRF \citep{vanBorkulo2014,Marsman2025}. The primary aim of such analyses is to recover the underlying network structure.

Bayesian edge selection addresses this aim by quantifying the evidence for each edge \citep{Marsman2022,Huth2023}. It places a spike-and-slab prior on the interaction parameters \citep{Mitchell1988,GeorgeMcCulloch1993}, which models each edge as present or absent. Averaging over the graphs that are plausible under the data then yields the posterior inclusion probability of each edge and its inclusion Bayes factor \citep{KassRaftery1995}. The inclusion Bayes factor quantifies the evidence for conditional dependence against conditional independence, and can therefore also support the absence of an edge \citep{Sekulovski2024}.

For discrete variables, however, the posterior over graphs and parameters is hard to compute. The difficulty lies in the normalizing constant of the likelihood, which is a sum over all possible response patterns. The number of these patterns grows exponentially with the number of variables, which makes posterior inference doubly intractable \citep{Murray2006}. Full-likelihood samplers such as the double Metropolis--Hastings algorithm \citep[DMH;][]{Liang_2010,ParkHaran_2018} embed an auxiliary simulation within every move, which in edge selection is repeated for every edge in every iteration \citep{Marsman2025}.

The pseudo-likelihood \citep{Besag_1975,Lindsay1988} avoids the normalizing constant by replacing the likelihood with the product of the full conditional distributions of the variables. It is therefore much cheaper to compute, and is the basis of current Bayesian edge selection for discrete MRFs \citep{Marsman2022,Marsman2025}. However, this comes at a price: the pseudo-likelihood gives consistent estimates, but the standard errors computed from it are too small \citep{Keetelaar2024}, and the pseudo-posterior is too concentrated \citep{Miller2021}. Because the inclusion Bayes factor of an edge depends on the width of the posterior distribution of its interaction, this overconcentration distorts the evidence for that edge. In a comparison with DMH, \citet{Marsman2025} found that the pseudo-likelihood gave more evidence for including edges and less for excluding them. They attributed this difference to the underestimated posterior variance and suggested correcting the curvature of the pseudo-likelihood around its mode.

When the graph is fixed and only the parameters are estimated, such corrections exist. The pseudo-likelihood can be raised to a power to correct its overall scale \citep{Pauli2011}, or adjusted by an affine map of its parameters to correct its curvature \citep{ChandlerBate2007,Ribatet2012,StoehrFriel2015}, and the pseudo-posterior draws can also be rescaled after sampling \citep{Bouranis2017}. Adjusted pseudo-likelihoods have also been used to compare a few exponential random graph models \citep{Bouranis2018}. For discrete MRFs, coordinate rescaling \citep[CoRe;][]{Arena2026} builds such an affine map into the sampler, at a cost far below that of full-likelihood samplers. For edge selection, however, rescaling the draws does not help: the inclusion probabilities stay unchanged, because the selection happens inside the sampler. \citet{Arena2026} pointed out that rescaling within the sampler also suits priors that act on specific parameters, and illustrated this with a continuous spike-and-slab prior. Here, we consider the discrete spike-and-slab prior \citep{Mitchell1988,Marsman2025}, which sets absent edges exactly to zero. Selecting edges under this prior requires a sampler that moves between graphs on the rescaled coordinates, and we develop such a sampler.

We make two contributions. First, we show that edge selection with the pseudo-likelihood overstates the evidence for edges, and that this overstatement does not vanish as the sample size grows. Second, we propose \COREM, a coordinate-rescaled edge-selection sampler for mixtures of mutually singular distributions \citep[MoMS;][]{Gottardo2008,Marsman2025}, which places the spike-and-slab prior on the rescaled coordinates, so that the rescaling acts on the selection. We evaluate \COREM\ against a full-likelihood reference in a simulation study with networks of up to $20$ variables and in an application to the $21$ items of the Beck Depression Inventory-II \citep[BDI-II;][]{Beck1996,Everaert2019}. The methodology will become available in the R package \texttt{bgms} \citep{R-bgms}. The code to reproduce our results, including the version of the package \texttt{dmrfit} \citep{R-dmrfit} used here, is available at \zenodorepo.

The paper is organized as follows. Section~\ref{sec:dmrf} introduces the ordinal MRF and its pseudo-likelihood. Section~\ref{sec:edge-selection} presents Bayesian edge selection and the MoMS sampler, and shows on a running example the overconfidence of the pseudo-likelihood sampler (\PLM). Section~\ref{sec:core-moms} introduces \COREM, with its prior on the rescaled coordinates and its rescaling matrix. Section~\ref{sec:simulation} describes the reference posterior and the evaluation metrics, and reports the simulation study. Section~\ref{sec:application} presents the empirical application, and Section~\ref{sec:discussion} discusses the results and the directions for future work that within-sampler coordinate rescaling opens.

\section{Discrete Markov Random Fields}
\label{sec:dmrf}

A discrete Markov random field models the conditional dependence between discrete random variables. Here, we focus on the ordinal MRF (OMRF; \citealp{Marsman2025}). The proposed method, however, applies to discrete MRFs in general. Let $\X = (\X_1, \dots, \X_n)$ denote the responses of $n$ observations on $p$ ordinal variables, each with categories $\{0, 1, \dots, m\}$, and $\X_\nu = (X_{\nu 1}, \dots, X_{\nu p})$ the $p\text{-variate}$ response pattern of observation $\nu$.

The full likelihood is
\begin{equation}
  f(\X;\etab) = \prod_{\nu=1}^{n} f(\X_\nu;\etab)
  = \frac{1}{Z(\etab)^n}\exp\Big\{\sum_{\nu=1}^{n}\mathbf{s}(\X_\nu)^\top\etab\Big\},
  \qquad
  Z(\etab) = \sum_{\mathbf{x} \in \{0,\dots,m\}^p} \exp\{\mathbf{s}(\mathbf{x})^\top\etab\},
  \label{eq:likelihood}
\end{equation}
with
\[
  \mathbf{s}(\X_\nu)^\top\etab = \sum_{i=1}^{p}\sum_{h=1}^{m}\mu_{ih}\,\mathcal{I}(X_{\nu i} = h) + \sum_{i<j}\theta_{ij}\,X_{\nu i}X_{\nu j}.
\]
Throughout the paper $\mathcal{I}(\cdot)$ is the indicator function, equal to one if the condition in its argument holds and zero otherwise. The parameter vector $\etab = (\mub, \thetab)$ collects the $pm$ thresholds $\mu_{ih}$, quantifying the tendency of variable $i$ to respond in category $h$ that is not explained by the other variables, and the $K = p(p-1)/2$ interactions $\theta_{ij}$, which capture the pairwise conditional association between variables $i$ and $j$ given the others. Variables $i$ and $j$ are conditionally independent given the rest exactly when $\theta_{ij} = 0$, so the graph of the OMRF is the set of pairs with $\theta_{ij} \neq 0$. The normalizing constant $Z(\etab)$ sums over $(m+1)^p$ response patterns: $4^{10} \approx 10^6$ for ten four-category items and $4^{21} \approx 4 \times 10^{12}$ for the $21$ items of Section~\ref{sec:application}.

\subsection{The Pseudo-Likelihood}
\label{subsec:pseudo-likelihood}

The pseudo-likelihood replaces the joint distribution by the product of the full conditionals \citep{Besag_1975,Lindsay1988},
\begin{equation}
  \PL(\X;\etab) = \prod_{\nu=1}^{n}\prod_{i=1}^{p} f(X_{\nu i} \mid \X_{\nu(-i)};\etab),
  \qquad
  f(X_{\nu i} = h \mid \X_{\nu(-i)};\etab)
  = \frac{\exp\{\mu_{ih} + h\,r_{\nu i}\}}{1 + \sum_{c=1}^{m}\exp\{\mu_{ic} + c\,r_{\nu i}\}},
  \label{eq:pseudo-likelihood}
\end{equation}
with $\mu_{i0} = 0$ and the rest score $r_{\nu i} = \sum_{j \neq i}\theta_{ij}X_{\nu j}$. Each conditional is a multinomial logistic regression of a variable on the others, normalized over $m+1$ categories only, so the cost to evaluate the pseudo-likelihood is $O(npm)$. A change of $\theta_{ij}$ affects only the conditionals of variables $i$ and $j$, which makes single-edge updates cheap.

We write $\etab^\star$ for the maximizer of the pseudo-likelihood of the full model, with all edges present and without the prior, that is the maximum pseudo-likelihood estimate, and $\Hm$ for the Hessian of $\log\PL(\X;\etab)$ at $\etab^\star$. Under standard regularity conditions, the pseudo-posterior concentrates around $\etab^\star$ with covariance $(-\Hm)^{-1}$ \citep{Miller2021}, whereas the sampling covariance of the maximum pseudo-likelihood estimator is the Godambe covariance $(-\Hm)^{-1}\mathbf{J}(-\Hm)^{-1}$, with $\mathbf{J}$ the variance of the score \citep{Godambe1960}. The two differ because the conditionals are not independent pieces of information: each interaction $\theta_{ij}$ enters the conditionals of both variables $i$ and $j$, which are evaluated on the same observations, so the pseudo-likelihood counts the information about it roughly twice. As a result, the pseudo-posterior is narrower than the full-likelihood posterior, as the running example of Section~\ref{subsec:overconfidence} shows.

\section{Bayesian Edge Selection}
\label{sec:edge-selection}

\subsection{The Spike-and-Slab Prior}
\label{subsec:spike-and-slab}

To perform Bayesian edge selection, we introduce an indicator $\gamma_{ij} \in \{0,1\}$ for each edge and place a spike-and-slab prior on the interactions \citep{Mitchell1988,Marsman2025}:
\begin{equation}
  \pi(\theta_{ij} \mid \gamma_{ij}) = (1-\gamma_{ij})\,\mathcal{I}(\theta_{ij} = 0) + \gamma_{ij}\,\mathcal{I}(\theta_{ij} \neq 0)\,\fslab(\theta_{ij}),
  \label{eq:spike-and-slab}
\end{equation}
so that an absent interaction is equal to zero (the spike) and a present one has the continuous density $\fslab$ (the slab). We use a Cauchy$(0, 2.5)$ slab, beta-prime$(0.5, 0.5)$ priors on $\exp(\mu_{ih})$ for the thresholds, as in \citet{Marsman2025}, and a beta-Bernoulli$(a, b)$ prior on the indicators, in which the inclusion probability $\pi \sim \mathrm{Beta}(a, b)$ is integrated out,
\begin{equation}
  p(\gammab) = \frac{B(a + s,\, b + K - s)}{B(a, b)}, \qquad s = \sum_{i<j}\gamma_{ij},
  \label{eq:beta-bernoulli}
\end{equation}
with $a = b = 1$. This prior is uniform on the number of edges $s$ and corrects for multiplicity \citep{ScottBerger2010}.

The posterior inclusion probability (PIP) of an edge is $\pi(\gamma_{ij} = 1 \mid \X)$, and its inclusion Bayes factor is the ratio of the posterior and the prior inclusion odds,
\begin{equation}
  \mathrm{BF}_{10,ij} = \frac{\pi(\gamma_{ij} = 1 \mid \X)}{\pi(\gamma_{ij} = 0 \mid \X)}
  \Big/ \frac{p(\gamma_{ij} = 1)}{p(\gamma_{ij} = 0)},
  \label{eq:inclusion-bf}
\end{equation}
the evidence for conditional dependence against conditional independence, averaged over the rest of the graph \citep{Sekulovski2024}. Given that all methods compared in this paper use the same prior, differences in their log posterior inclusion odds are differences in their log inclusion Bayes factors. A single graph can be selected as the median probability graph, which includes the edges with $\mathrm{PIP} > 0.5$ \citep{BarbieriBerger2004}.

\subsection{The MoMS Formulation}
\label{subsec:moms}

Under~\eqref{eq:spike-and-slab}, the posterior of $(\etab, \gammab)$ is a mixture of mutually singular distributions \citep[MoMS;][]{Petris2003,Gottardo2008,vandenBerghEtAl_2026}: for a graph $\gammab$ it is supported on the set where $\theta_{ij} = 0$ if $\gamma_{ij} = 0$ and $\theta_{ij} \neq 0$ if $\gamma_{ij} = 1$, and these sets are disjoint across graphs. Writing $\ell(\etab)$ for the log-likelihood used by a sampler, the target distribution is
\begin{equation}
  \pi(\etab, \gammab \mid \X) \propto \exp\{\ell(\etab)\}
  \prod_{i,h}p(\mu_{ih}) \prod_{i<j}\pi(\theta_{ij} \mid \gamma_{ij})\;p(\gammab),
  \label{eq:moms-target}
\end{equation}
with $\pi(\theta_{ij} \mid \gamma_{ij})$ as in~\eqref{eq:spike-and-slab}. Thus, the state maintains a fixed dimension, and moves between graphs are ordinary Metropolis--Hastings moves,
without the Jacobian and the dimension matching of reversible jump \citep{Green1995}. The samplers of this paper differ only in $\ell$:
\begin{itemize}[nosep]
  \item \EXM: the full log-likelihood $\log f(\X;\etab)$ of~\eqref{eq:likelihood}, with $Z(\etab)$ computed by enumerating all possible response patterns;
  \item \DMHM: the full log-likelihood with the ratio of normalizing constants estimated from auxiliary draws, as in DMH \citep{Liang_2010,LiangJin2013}, with bridge sampling \citep{MengWong_1996} in the block move (Appendix~\ref{app:dmh});
  \item \PLM: the log pseudo-likelihood $\log\PL(\X;\etab)$ of~\eqref{eq:pseudo-likelihood}, as in \citet{Marsman2025};
  \item \COREM: the log pseudo-likelihood evaluated on rescaled coordinates (Section~\ref{sec:core-moms}).
\end{itemize}
All four samplers share the moves (Section~\ref{subsec:moves}), the phases (Section~\ref{subsec:phases}), and the estimator of the inclusion probabilities (Appendix~\ref{app:acceptance}).

\subsection{The Moves}
\label{subsec:moves}

One iteration first updates every edge, in a random order, and then the continuous parameters jointly. We index the edges by $k = 1, \dots, K$ when convenient, write $\theta_k$ and $\gamma_k$ for the interaction parameter and the indicator of edge $k$, and $\etab^{(k=0)}$ for $\etab$ with $\theta_k = 0$.

\paragraph{Within move.} If edge $k$ is present, $\theta_k$ is updated by a one-dimensional Metropolis-adjusted Langevin (MALA) move, with a step size $\varepsilon_k^2$ adapted during burn-in.

\paragraph{Add/delete move.} Following \citet{Marsman2025}, the proposal for the pair $(\gamma_k, \theta_k)$ factorizes as $q(\theta_k', \gamma_k' \mid \theta_k, \gamma_k) = q(\theta_k' \mid \theta_k, \gamma_k')\,q(\gamma_k' \mid \gamma_k)$: the indicator is flipped, $\gamma_k' = 1 - \gamma_k$, and $\theta_k'$ is set to zero for a delete or drawn from a proposal density for an add. The proposed state is accepted with probability
\begin{equation}
  \alpha = \min\left\lbrace 1,\;
  \frac{\exp\{\ell(\etab')\}}{\exp\{\ell(\etab)\}} \times
  \frac{\pi(\theta_k' \mid \gamma_k')\,p(\gammab')}{\pi(\theta_k \mid \gamma_k)\,p(\gammab)} \times
  \frac{q(\theta_k \mid \theta_k', \gamma_k)\,q(\gamma_k \mid \gamma_k')}{q(\theta_k' \mid \theta_k, \gamma_k')\,q(\gamma_k' \mid \gamma_k)}
  \right\rbrace,
  \label{eq:moms-acceptance}
\end{equation}
the product of the likelihood, the prior and the proposal ratios, with $\pi(\theta_k \mid \gamma_k)$ as in~\eqref{eq:spike-and-slab} and the proposal density
\[
  q(\theta_k' \mid \theta_k, \gamma_k') = (1-\gamma_k')\,\mathcal{I}(\theta_k' = 0) + \gamma_k'\,\mathcal{I}(\theta_k' \neq 0)\,q_k(\theta_k').
\]
For an add, $\theta_k'$ is drawn from the Newton proposal $q_k$, built at $\theta_k = 0$,
\begin{equation}
  q_k = \N\big(g_0 / I_0,\; 1 / I_0\big),
  \label{eq:newton-proposal}
\end{equation}
where $g_0$ and $-I_0$ are the first and second derivatives of $\ell(\etab) + \log\fslab(\theta_k)$ in $\theta_k$ at $\etab^{(k=0)}$. Because $q_k$ depends only on the other coordinates, it is the same density for an add and for the reverse delete, and in~\eqref{eq:moms-acceptance} the indicator functions of the prior and of the proposal are equal to one at the values at which they are evaluated, so that only $\fslab$ and $q_k$ remain. The prior odds of the beta-Bernoulli prior are $(a + s)/(b + K - 1 - s)$ for an add and $(b + K - s)/(a + s - 1)$ for a delete, with $s$ the number of present edges before the move (Appendix~\ref{app:acceptance}).

The Newton proposal is a Gaussian approximation of the conditional posterior of $\theta_k$ given that the edge is present and given the other parameters. It is the second-order between-model proposal of \citet{Brooks2003}, with the state without the edge, $\theta_k = 0$, as centering point. The closer $q_k$ is to that conditional posterior, the less the probability of accepting an add depends on the value $\theta_k'$ drawn, which improves the mixing of the indicators.

\paragraph{Block move.} After the edge pass, the thresholds and the present interactions, $\bm{x} = (\mub, \thetab_{\mathcal{A}})$ with $\mathcal{A} = \{k : \gamma_k = 1\}$, are updated jointly, with $\gammab$ fixed, by a FisherMALA move \citep{Titsias2024},
\begin{equation}
  q(\bm{x}' \mid \bm{x}) = \N\big(\bm{x} + \tfrac{\sigma^2}{2}\,\mathbf{S}_{\mathcal{A}}\nabla\log\pi(\bm{x}),\;
  \sigma^2\,\mathbf{S}_{\mathcal{A}}\big).
  \label{eq:fishermala}
\end{equation}
Its preconditioner is derived from a covariance matrix $\mathbf{M}$ of all parameters, learned on the full network (Section~\ref{subsec:phases}). The block moves with the absent interactions held at zero, $\mathcal{B} = \{k : \gamma_k = 0\}$, so its target is the posterior of $\bm{x}$ given $\thetab_{\mathcal{B}} = \bm{0}$. Under a Gaussian approximation with covariance $\mathbf{M}$, the covariance of this conditional distribution is the Schur complement
\[
  \mathbf{S}_{\mathcal{A}} = \mathbf{M}_{\mathcal{AA}} - \mathbf{M}_{\mathcal{AB}}\mathbf{M}_{\mathcal{BB}}^{-1}\mathbf{M}_{\mathcal{BA}},
\]
which is therefore the natural preconditioner.

\paragraph{Order of the moves.} Within each edge, the within move comes before the add/delete move, so that an edge added in an iteration is not updated by a within move until the next iteration. The block move that follows the edge pass can still change its value. The order of the edges is drawn at random in every iteration.

\paragraph{Inclusion probabilities.} We estimate the PIPs with the Rao--Blackwellized estimator, the average over the kept iterations of $\gamma_k^{\mathrm{before}} + (1 - 2\gamma_k^{\mathrm{before}})\,\alpha$, where $\gamma_k^{\mathrm{before}}$ is the indicator of edge $k$ before its add/delete move and $\alpha$ is the acceptance probability~\eqref{eq:moms-acceptance} of the flip (Appendix~\ref{app:acceptance}).

\begin{figure}[tp]
\centering
\begin{tikzpicture}[
  phase/.style={draw, rounded corners, align=center, minimum height=2.3cm, text width=3.0cm, font=\footnotesize},
  >=stealth]
  \node[phase, fill=gray!10] (p1) at (0,0) {\textbf{1. Warm-up}\\ full network\\ MALA\\ tune $\sigma^2$};
  \node[phase, fill=gray!10, right=0.3cm of p1] (p2) {\textbf{2. Preconditioner}\\ full network\\ FisherMALA\\ learn $\mathbf{M}$};
  \node[phase, fill=gray!10, right=0.3cm of p2] (p3) {\textbf{3. Selection burn-in}\\ edge selection\\ $\mathbf{M}$ frozen\\ tune $\sigma^2$, $\varepsilon_k^2$};
  \node[phase, fill=goldenrod!25, right=0.3cm of p3] (p4) {\textbf{4. Sampling}\\ edge selection\\ adaptation frozen\\ draws kept};
  \draw[->, thick] (p1) -- (p2);
  \draw[->, thick] (p2) -- (p3);
  \draw[->, thick] (p3) -- (p4);
  \draw[decorate, decoration={brace, amplitude=6pt, mirror}] ([yshift=-3pt]p1.south west) -- ([yshift=-3pt]p3.south east)
    node[midway, below=8pt, font=\footnotesize] {burn-in (discarded)};
  \draw[decorate, decoration={brace, amplitude=6pt}] ([yshift=3pt]p1.north west) -- ([yshift=3pt]p2.north east)
    node[midway, above=8pt, font=\footnotesize] {all edges present};
  \draw[decorate, decoration={brace, amplitude=6pt}] ([yshift=3pt]p3.north west) -- ([yshift=3pt]p4.north east)
    node[midway, above=8pt, font=\footnotesize] {Algorithm~\ref{alg:iteration}};
\end{tikzpicture}
\caption{Phases of the sampler. In the simulation study, phase 1 consists of $500$ iterations, phases 1--2 end at half of the
burn-in of $15{,}500$ iterations, phase 3 at its end, and phase 4 keeps $20{,}000$ iterations.}
\label{fig:phases}
\end{figure}
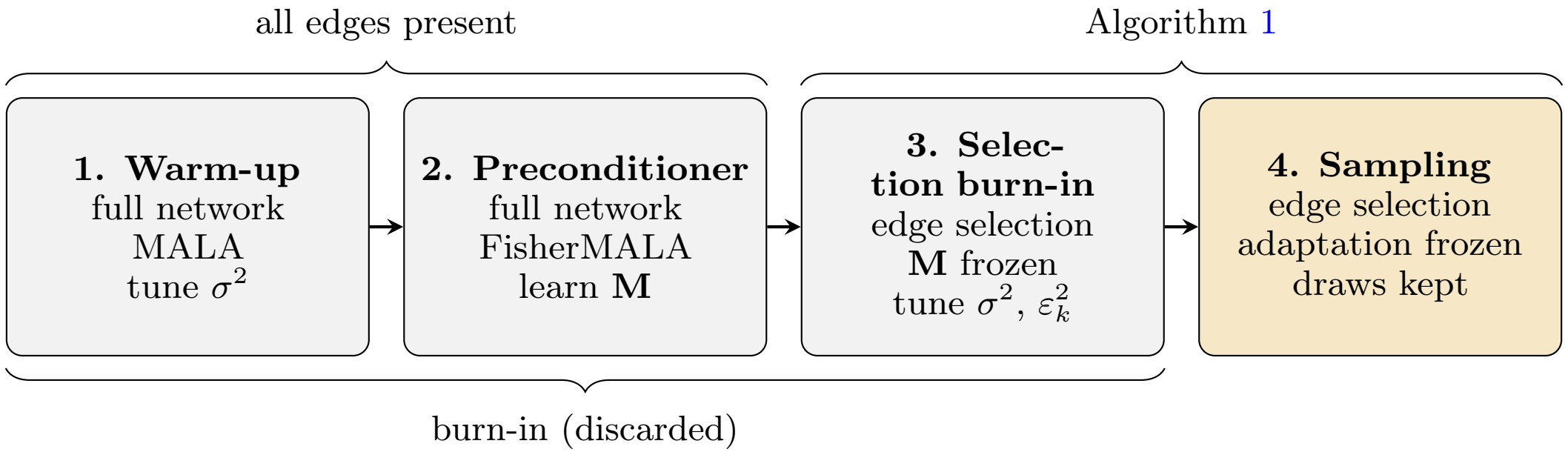

\begin{algorithm}[tp]
\caption{One edge-selection iteration (phases 3--4)}
\label{alg:iteration}
\begin{algorithmic}[1]
\Require state $(\etab, \gammab)$; frozen preconditioner $\mathbf{M}$; step sizes $\sigma^2$, $\varepsilon_k^2$
\State draw a random permutation $\kappa$ of $\{1,\dots,K\}$
\For{$k = \kappa_1, \dots, \kappa_K$}
  \If{$\gamma_k = 1$} \Comment{within move}
    \State propose $\theta_k'$ by one-dimensional MALA and accept or reject
  \EndIf
  \State compute $g_0$, $I_0$ at $\etab^{(k=0)}$ and set $q_k = \N(g_0/I_0,\, 1/I_0)$ \Comment{add/delete move}
  \If{$\gamma_k = 0$}
    \State propose $\theta_k' \sim q_k$; with probability $\alpha$ of~\eqref{eq:moms-acceptance} set $(\theta_k, \gamma_k) \gets (\theta_k', 1)$
  \Else
    \State with probability $\alpha$ of~\eqref{eq:moms-acceptance} set $(\theta_k, \gamma_k) \gets (0, 0)$
  \EndIf
  \State add $\gamma_k^{\mathrm{before}} + (1 - 2\gamma_k^{\mathrm{before}})\,\alpha$ to the Rao--Blackwell sum of edge $k$
\EndFor
\State $\mathcal{A} \gets \{k : \gamma_k = 1\}$, $\mathbf{S}_{\mathcal{A}} \gets$ Schur complement of $\mathbf{M}$ \Comment{block move}
\State propose $(\mub', \thetab_{\mathcal{A}}')$ by FisherMALA~\eqref{eq:fishermala} and accept or reject
\end{algorithmic}
\end{algorithm}

\subsection{Phases of the Sampler}
\label{subsec:phases}

The burn-in has three phases, followed by the sampling phase (Figure~\ref{fig:phases}). In phases 1 and 2 all edges are present and the block move updates all parameters: phase 1 runs MALA with an identity preconditioner to bring the chain from its starting value, the pseudo-posterior mode of the full model, to the high-density region of the posterior, and phase 2 runs FisherMALA and learns $\mathbf{M}$. In phase 3 the edge pass is switched on, with $\mathbf{M}$ frozen, while the step sizes $\sigma^2$ and $\varepsilon_k^2$ still adapt. In phase 4 all adaptation is frozen and the draws are kept. Algorithm~\ref{alg:iteration} summarizes one iteration of phases 3 and 4.

The full-network warm-up serves two purposes. First, the add/delete moves are local: each move decides on one edge given the current values of all other parameters, so selection that starts far from the high-density region conditions its early decisions on an unrepresentative rest of the network, and edges removed in this transient phase must be re-added by moves that are rarely accepted. Second, FisherMALA learns its preconditioner from successive gradients, which assumes a target of fixed dimension. $\mathbf{M}$ is therefore learned only in phase 2, on the full network, and frozen before the edges start to switch. Phases 1--3 are discarded and need no proof of target invariance.

\begin{figure}[tp]
\centering
\def\svgwidth{\textwidth}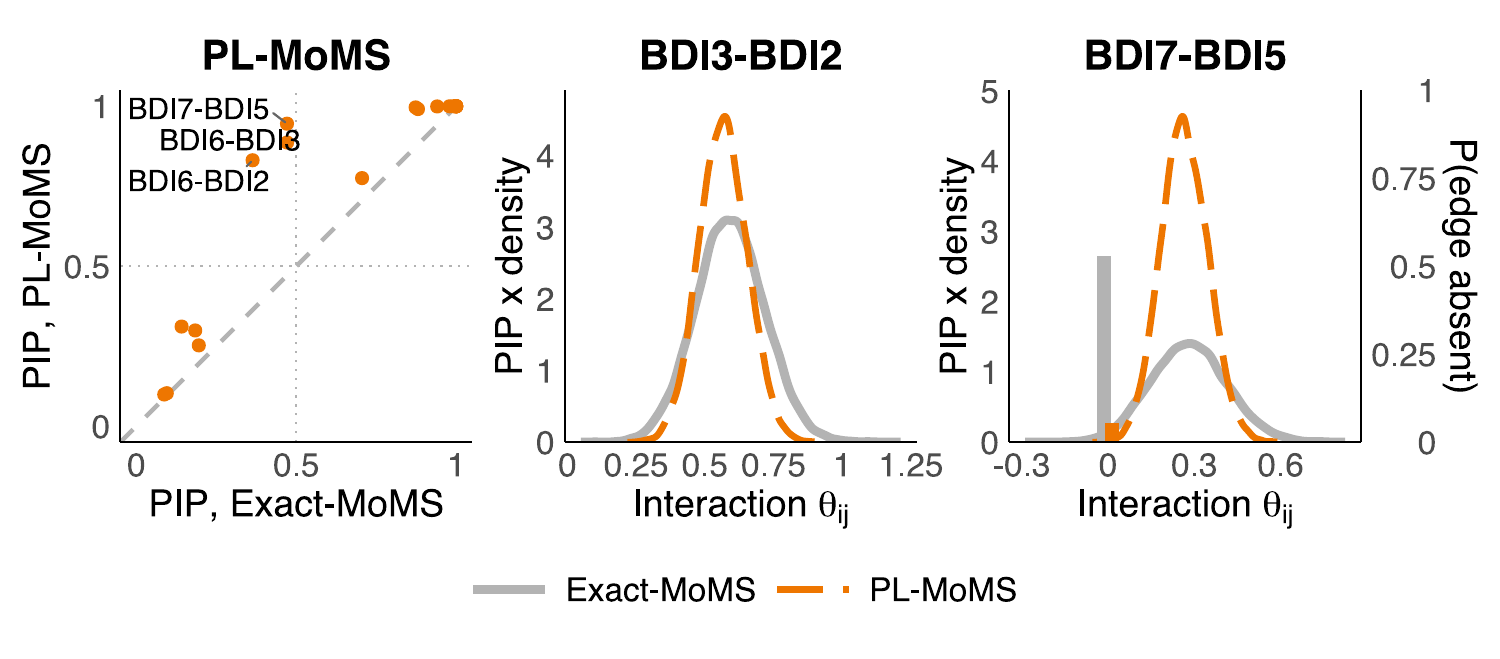
\caption{Running example: seven items of the BDI-II ($p = 7$, $n = 468$). \textit{Left}: posterior inclusion probabilities of the $21$ edges under \PLM\ against \EXM. \textit{Points}: means over four chains. \textit{Labels}: the edges discussed in the text. \textit{Dashed line}: identity. \textit{Dotted lines}: the median probability threshold $0.5$. \textit{Middle and right}: posterior of the interactions of BDI3--BDI2, an edge that both samplers include, and of BDI7--BDI5, the edge with the largest difference in inclusion probability, under \EXM\ (solid gray line) and \PLM\ (dashed orange line). \textit{Curves (left axis)}: the continuous part of the posterior, whose area is the inclusion probability. \textit{Bars at zero (right axis)}: the probability that the edge is absent.}
\label{fig:running-example-pseudo}
\end{figure}

\subsection{The Overconfidence of the Pseudo-Likelihood: the \PLM\ Sampler}
\label{subsec:overconfidence}

\PLM\ is the sampler with $\ell(\etab) = \log\PL(\X;\etab)$, and its target is the pseudo-posterior with the spike-and-slab prior. We show on a running example how its posterior inclusion probabilities differ from those of the exact posterior, and why.

We consider seven items of the Beck Depression Inventory-II \citep[BDI-II;][]{Beck1996}: pessimism (BDI2), past failure (BDI3), guilty feelings (BDI5), punishment feelings (BDI6), self-dislike (BDI7), self-criticalness (BDI8) and worthlessness (BDI14). The data are the responses of $n = 468$ adults from the United States, on a four-point Likert scale \citep{Everaert2019}. The OMRF has $21$ thresholds and $21$ interactions, and its normalizing constant sums over $4^7 = 16{,}384$ response patterns, thus \EXM\ is feasible and serves as the reference. Each sampler runs four chains with a burn-in of $15{,}500$ iterations and $100{,}000$ kept iterations, with the priors of Section~\ref{subsec:spike-and-slab}.

In Figure~\ref{fig:running-example-pseudo}, the left panel compares the posterior inclusion probabilities of \PLM\ with those of \EXM. The edges with strong evidence have $\mathrm{PIP} \approx 1$ under both samplers. For edges with moderate evidence, \PLM\ pushes the PIP towards one: BDI7--BDI5 has $0.95$ against $0.47$ under \EXM, BDI6--BDI3 $0.89$ against $0.47$, and BDI6--BDI2 $0.83$ against $0.36$. Averaged over the $21$ edges, \PLM\ overstates the log inclusion odds by $0.98$, and its median probability graph contains three edges that the exact one does not. The other two panels show the posterior of two interactions. For BDI3--BDI2 (central panel), an edge present under both samplers, the posterior of \PLM\ is close in location to the exact one (mean $0.57$ against $0.59$) but narrower (standard deviation $0.088$ against $0.127$).
For BDI7--BDI5 (right panel), the narrower posterior turns into evidence: \PLM\ gives the edge a probability of $0.05$ of being absent, against $0.53$ under \EXM, including an edge that the exact posterior excludes.

To see why a posterior that is too narrow inflates the evidence for an edge, consider its inclusion Bayes factor, which weighs how far the estimate lies from zero, measured in posterior standard deviations, against an Occam penalty for the precision of the posterior relative to the slab \citep{KassRaftery1995}. The pseudo-likelihood changes the location of the posterior comparatively little \citep{Keetelaar2024, Marsman2025}. On the running example, however, its standard deviations of the interactions that \EXM\ includes are $0.70$ (median) of the exact ones. Each estimate therefore lies about $1/0.70\approx1.4$ times as many standard deviations from zero, which, unless the estimate is close to zero, raises the evidence for inclusion more than the larger Occam penalty lowers it. The effect on the PIPs is largest for edges with moderate evidence. The overstatement of the evidence does not disappear as $n$ grows, because the ratio of the standard deviations does not depend on $n$.

\section{The Coordinate-Rescaled MoMS Sampler}
\label{sec:core-moms}

\COREM\ keeps the pseudo-likelihood and corrects its curvature through the coordinate rescaling of \citet{Arena2026}. As in CoRe for estimation, only the pseudo-likelihood is transformed through an affine map and the prior is placed on the rescaled coordinates. For edge selection, this is a spike-and-slab prior.

\subsection{Coordinate Rescaling of the Pseudo-Likelihood}
\label{subsec:core-map}

The sampler works on the transformed parameters
\begin{equation}
  \betab = \A(\etab - \etab^\star) + \etab^\star, \qquad
  \etab(\betab) = \A^{-1}(\betab - \etab^\star) + \etab^\star,
  \label{eq:core-map}
\end{equation}
with $\etab^\star$ the maximum pseudo-likelihood estimate of the full model (Section~\ref{subsec:pseudo-likelihood}) and $\A$ the rescaling matrix of Section~\ref{subsec:rescaling-matrix}, both computed once before sampling. Writing $\beta_k$ for the coordinate of $\betab$ that corresponds to edge $k$, the spike-and-slab prior~\eqref{eq:spike-and-slab} is placed on $\betab$: $\gamma_k = 0$ sets $\beta_k = 0$. The target is
\begin{equation}
  \pi(\betab, \gammab \mid \X) \propto \PL\big(\X;\etab(\betab)\big)
  \prod_{l}p(\beta_{\mu,l}) \prod_{k:\,\gamma_k = 1}\fslab(\beta_k)\;p(\gammab),
  \label{eq:core-target}
\end{equation}
that is, the MoMS target~\eqref{eq:moms-target} with state $\betab$ and $\ell(\betab) = \log\PL(\X;\etab(\betab))$. The function $\betab \mapsto \PL(\X;\etab(\betab))$ is an adjusted pseudo-likelihood: an affine reparameterization of the pseudo-likelihood centered at its maximum, constructed such that its curvature aligns with a target covariance. This is the curvature adjustment of composite likelihoods of \citet{ChandlerBate2007}, adapted for Bayesian inference by \citet{Ribatet2012}, who similarly defined priors and proposals on the rescaled parameter. Here we use this adjustment for edge selection, with a discrete spike-and-slab prior that places a point mass at zero on the rescaled coordinates.

All moves of Section~\ref{subsec:moves} carry over with $\theta_k$ replaced by $\beta_k$. The acceptance probability of an add/delete move is
\begin{equation}
  \alpha = \min\left\lbrace 1,\;
  \frac{\PL\big(\X;\etab(\betab')\big)}{\PL\big(\X;\etab(\betab)\big)} \times
  \frac{\pi(\beta_k' \mid \gamma_k')\,p(\gammab')}{\pi(\beta_k \mid \gamma_k)\,p(\gammab)} \times
  \frac{q(\beta_k \mid \beta_k', \gamma_k)\,q(\gamma_k \mid \gamma_k')}{q(\beta_k' \mid \beta_k, \gamma_k')\,q(\gamma_k' \mid \gamma_k)}
  \right\rbrace,
  \label{eq:core-acceptance}
\end{equation}
where the prior and the proposal ratios are on the $\betab$ scale and only the pseudo-likelihood ratio is evaluated at the mapped parameters. The gradient of the log pseudo-likelihood follows from the chain rule, $\nabla_{\betab}\ell(\betab) = \A^{-\top}\nabla_{\etab}\log\PL(\X;\etab)$ at $\etab = \etab(\betab)$. Because $\A^{-1}$ is dense, a change of $\beta_k$ moves every coordinate of $\etab(\betab)$, thresholds included, and an edge move evaluates the conditionals of all $p$ variables.

\subsection{Spike-and-Slab Prior on the Rescaled Coordinates}
\label{subsec:prior-placement}

CoRe for estimation \citep{Arena2026} places the prior on $\betab$. With a spike-and-slab prior, the choice between $\etab$ and $\betab$ has a further consequence. The results below show that the validity of the sampler does not depend on where the prior is placed, but that the placement of the spike decides whether the rescaling acts on the selection. Proofs are in Appendix~\ref{app:proofs}.

\begin{proposition}[Validity]
\label{prop:validity}
Let $\pi_{\betab}(\betab, \gammab)$ be any proper prior of spike-and-slab form, under which $\beta_k = 0$ if $\gamma_k = 0$, and $\beta_k \neq 0$ with a density if $\gamma_k = 1$. Each move of Algorithm~\ref{alg:iteration}, carried out on $\betab$, satisfies detailed balance with respect to $\pi(\betab, \gammab \mid \X) \propto \PL(\X;\etab(\betab))\,\pi_{\betab}(\betab, \gammab)$, leaving this distribution invariant.
\end{proposition}

\begin{proposition}[The spike depends on the coordinates]
\label{prop:spike}
Let $\A$ in~\eqref{eq:core-map} be any invertible matrix.
\begin{enumerate}[label=(\roman*), nosep]
  \item If the spike-and-slab prior $\pi_{\etab}(\etab, \gammab)$ is placed on $\etab$ and evaluated at $\etab(\betab)$ together with the pseudo-likelihood, the target on $(\betab, \gammab)$ is the image of the \PLM\ posterior under the map. Its marginal of $\gammab$ is that of \PLM\ for every $\A$, and given $\gamma_k = 0$ its draws lie on the hyperplane $\{\betab : \eta_k(\betab) = 0\}$, on which $\beta_k \neq 0$ in general.
  \item If the spike-and-slab prior $\pi_{\betab}(\betab, \gammab)$ is placed on $\betab$ and only the pseudo-likelihood is evaluated at $\etab(\betab)$, as in~\eqref{eq:core-target}, the posterior of the indicators is
  \[
    \pi(\gammab \mid \X) \propto p(\gammab)\int \PL\big(\X;\etab(\betab)\big)\,\pi_{\betab}(\betab \mid \gammab)\,d\betab_{\gammab},
  \]
  which depends on $\A$ in general, and equals that of \PLM\ when $\A = \mathbf{I}$ and $\pi_{\betab} = \pi_{\etab}$.
\end{enumerate}
\end{proposition}

Part~(i) of Proposition~\ref{prop:spike} extends the invariance of the inclusion probabilities of \citet[Proposition~3]{Arena2026}, shown for priors with a density, to a point mass at zero. The prior must therefore be on $\betab$: a reparameterization of a model whose spike is on $\etab$ cannot change its selection. With the spike on $\betab$, the evidence for an edge comes from the adjusted pseudo-likelihood, whose curvature at $\etab^\star$ is $\V^{-1}$ (Section~\ref{subsec:rescaling-matrix}), and is not overstated when $\V$ approximates the full-likelihood covariance. The placement of the slab matters much less. Given the graph, the slab contributes a term of order one to the log posterior against the order $n$ of the pseudo-likelihood, so its influence on the posterior mean vanishes as $n$ grows \citep[eq.~2.6]{Pauli2011}.

In this model, $\betab$ is the parameter: the affine map rescales only the pseudo-likelihood, that is where the loss of efficiency lies, whereas the prior is placed directly on $\betab$. Setting $\beta_k = 0$ in the map gives
\begin{equation}
  \eta_k(\betab) = \sum_{j \neq k}[\A^{-1}]_{kj}\,(\beta_j - \eta^\star_j) + [\A^{-1}]_{kk}\,(0 - \eta^\star_k)
  + \eta^\star_k,
  \label{eq:eta-absent}
\end{equation}
which is not zero in general. A point mass at zero on one scale is not a point mass at zero on the other: the map is centered at $\etab^\star$ and not at the origin, and $\A^{-1}$ is dense, so that $\eta_k(\betab)$ also varies with all the other parameters. An edge that is absent on the $\betab$ scale would therefore appear with a nonzero interaction if $\eta_k(\betab)$ were read as its value. Therefore, $\etab(\betab)$ is not the parameter, but only the point at which the pseudo-likelihood is evaluated. Near $\etab^\star$, $\log\PL(\X;\etab(\betab)) \approx \log\PL(\X;\etab^\star) - \tfrac{1}{2}(\betab - \etab^\star)^\top\V^{-1}(\betab - \etab^\star)$, which has the shape of the quadratic approximation of the full log-likelihood, with $\betab$ in place of $\etab$, when $\V$ approximates the full-likelihood covariance. Hence $\beta_k = 0$ plays the role of $\theta_k = 0$, and we report the posterior of $\beta_k$ as that of $\theta_k$.

\subsection{The Rescaling Matrix}
\label{subsec:rescaling-matrix}

As in \citet{Arena2026}, the rescaling matrix is $\A = \bm{\Gamma}\mathbf{L}^\top$, with $\mathbf{L}$ and $\bm{\Gamma}$ lower-triangular Cholesky factors. The scale provides a calibrated curvature $-\Hm_{\mathrm{calibrated}}$, an approximation of the curvature of the full log-likelihood, for which we use the model-based GHW covariance described below. In \COREM\ the map is applied only to the pseudo-likelihood, and the prior is placed directly on $\betab$, so both factors are built from the likelihood alone,
\begin{equation}
  \mathbf{L}\mathbf{L}^\top = -\Hm, \qquad \bm{\Gamma}\bm{\Gamma}^\top = \V = (-\Hm_{\mathrm{calibrated}})^{-1},
  \label{eq:rescaling-matrix}
\end{equation}
where $\Hm$ is the Hessian of the log pseudo-likelihood at $\etab^\star$. The curvature of the adjusted pseudo-likelihood at $\etab^\star$ is then $\A^{-\top}(-\Hm)\A^{-1} = \V^{-1} = -\Hm_{\mathrm{calibrated}}$, which is the condition $\mathbf{C}^\top(-\Hm)\mathbf{C} = \Hm\mathbf{J}^{-1}\Hm$ of \citet[eq.~2.6]{Ribatet2012} with $\mathbf{C} = \A^{-1}$ when $\V$ is the Godambe covariance. The prior on $\betab$ adds its own curvature $\Hm_{\betab}$ to the target~\eqref{eq:core-target}, so the curvature of the log target at $\etab^\star$ is $-(\Hm_{\mathrm{calibrated}} + \Hm_{\betab})$. Including the curvature of the log prior in $\A$ as well would count the prior twice. For the same reason, the anchor $\etab^\star$ maximizes the pseudo-likelihood and not the pseudo-posterior. The adjusted pseudo-likelihood has its maximum where $\etab(\betab)$ maximizes the pseudo-likelihood, that is at $\betab = \etab^\star$, so the rescaling changes its curvature but not its location. Anchored at the pseudo-posterior mode instead, it would carry the pull of the prior, stretched by $\A$, and the prior on $\betab$ would add it a second time. Moreover, the spike-and-slab prior has no curvature of its own: it mixes a point mass at zero with a continuous slab, so it has a curvature only given the graph, and only along the present edges. A prior term in $\A$ would therefore fit one graph only, while a single $\A$ built from the pseudo-likelihood alone gives a valid target for every graph.

\paragraph{Model-based GHW.} We use the model-based Godambe--Huber--White (GHW) scale of \citet{Arena2026}, the expected Godambe covariance of the maximum pseudo-likelihood estimator under the fitted full model \citep{Godambe1960,Huber1967,White1980},
\begin{equation}
  \bm{\Sigma}_{\GHW} = (-\bar\Hm)^{-1}\,\mathbf{J}\,(-\bar\Hm)^{-1}, \qquad
  \bar\Hm = n\,\mathbb{E}\big[\nabla^2\log\PL(\mathbf{Y};\hat{\etab}_{\mathrm{MAP}})\big], \quad
  \mathbf{J} = n\,\mathrm{Var}\big[\nabla\log\PL(\mathbf{Y};\hat{\etab}_{\mathrm{MAP}})\big],
  \label{eq:ghw-mc}
\end{equation}
where $\hat{\etab}_{\mathrm{MAP}}$ is the mode of the pseudo-posterior of the full model, and the expectation and the variance are over a single response pattern $\mathbf{Y}$ drawn from the OMRF at $\hat{\etab}_{\mathrm{MAP}}$. Both are estimated from a simulation of $L = 10^5$ patterns, each obtained by five Gibbs iterations from a randomly chosen observed row (Appendix~\ref{app:ingredients}). The simulation is done before sampling and replaces the $n$ observed scores by $L \gg |\etab|$ simulated ones, where $|\etab| = pm + K$ is the number of parameters of the full model, so that $\mathbf{J}$ is full rank and its Monte Carlo error depends on $L$ and not on $n$. We set $\V = \bm{\Sigma}_{\GHW}$ in~\eqref{eq:rescaling-matrix}, so that $\bm{\Gamma}$ is the lower-triangular Cholesky factor of $\bm{\Sigma}_{\GHW}$, take $\mathbf{L}$ from the Hessian of the data at $\etab^\star$, and refer to the resulting sampler as \COREM.

The scale enters the evidence for every edge through $\A$, so its error translates into miscalibrated inclusion probabilities. The sandwich of the data, which estimates $\mathbf{J}$ from the $n$ observed scores, is singular when $n < |\etab|$ and is known to be biased downward and highly variable in small samples \citep{KauermannCarroll2001}, whereas the Monte Carlo error of the model-based scale depends on the number of simulated patterns and not on $n$ \citep{Arena2026}. Monte Carlo estimates of the Godambe information under the fitted model are standard when the empirical ones are unreliable \citep[Section~5.1]{Varin2011}, and are accurate even when few independent observations are available \citep{CattelanSartori2016}.

The covariance $\bm{\Sigma}_{\GHW}$ depends on the parameter at which the patterns are simulated. As in \citet{Arena2026}, we evaluate it at $\hat{\etab}_{\mathrm{MAP}}$ and not at the anchor $\etab^\star$, for two reasons. The covariance that determines posterior uncertainty is the one in the region where the posterior mass lies, and $\hat{\etab}_{\mathrm{MAP}}$ includes the pull of the prior. Moreover, in small samples the maximum pseudo-likelihood estimate can lie far from that region, for example when response categories are sparsely observed. Only the covariance is evaluated at $\hat{\etab}_{\mathrm{MAP}}$: the anchor remains $\etab^\star$, where the pseudo-score is zero.

\begin{figure}[tp]
\centering
\def\svgwidth{0.8\textwidth}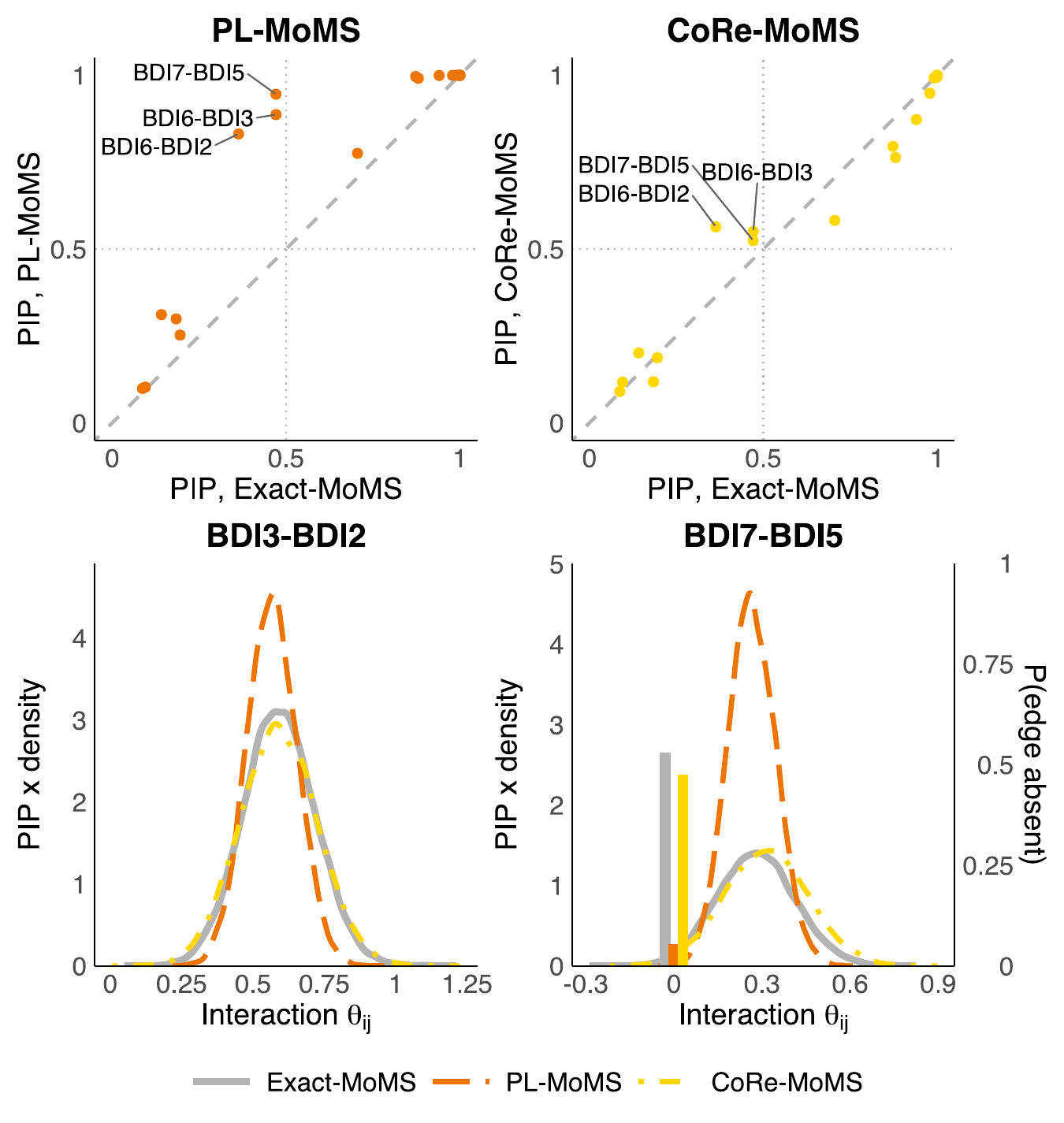
\caption{Running example: seven items of the BDI-II ($p = 7$, $n = 468$). \textit{Top}: posterior inclusion probabilities of the $21$ edges under \PLM\ (left) and \COREM\ (right) against \EXM. \textit{Points}: means over four chains. \textit{Labels}: the edges discussed in the text. \textit{Dashed line}: identity. \textit{Dotted lines}: the median probability threshold $0.5$. \textit{Bottom}: posterior of the interactions of BDI3--BDI2 and BDI7--BDI5 under \EXM\ (solid gray line), \PLM\ (dashed orange line) and \COREM\ (dot-dashed gold line). \textit{Curves (left axis)}: the continuous part of the posterior, whose area is the inclusion probability. \textit{Bars at zero (right axis)}: the probability that the edge is absent.}
\label{fig:running-example-core}
\end{figure}

\subsection{Running Example Continued}
\label{subsec:running-example-core}

Figure~\ref{fig:running-example-core} adds \COREM\ to the comparison of Figure~\ref{fig:running-example-pseudo}. The PIPs of \COREM\ differ from the exact ones by $0.044$ on average and by at most $0.20$, against $0.10$ and $0.47$ for \PLM, and its bias of the log inclusion odds is $-0.10$, against $0.98$. The three edges that \PLM\ includes and \EXM\ does not are the ones with moderate evidence. \COREM\ gives BDI6--BDI2 a PIP of $0.56$, BDI6--BDI3 $0.55$ and BDI7--BDI5 $0.52$, against $0.36$, $0.47$ and $0.47$ under \EXM\ and $0.83$, $0.89$ and $0.95$ under \PLM. All three lie just above $0.5$ under \COREM, so its median probability graph contains them as well, although their evidence is close to that of the exact posterior and far weaker than under \PLM.

In the bottom panels, \COREM\ is close to the exact posterior of both interactions. For BDI3--BDI2 the two have nearly the same mean ($0.59$ for both) and similar standard deviations ($0.136$ against $0.127$). For BDI7--BDI5, \COREM\ gives the edge a probability of $0.48$ of being absent, against $0.53$ under \EXM\ and $0.05$ under \PLM, and its standard deviation given inclusion is $0.143$ against $0.133$. Across the edges that \EXM\ includes, the standard deviations of \COREM\ are $10\%$ wider than the exact ones (median).

The remaining differences also concern the location of the posterior. \COREM\ is centered at the maximum pseudo-likelihood estimate, whereas the exact posterior follows the likelihood. Across the edges that \EXM\ includes, the posterior means of \COREM\ differ from the exact ones by a median of $0.11$ exact posterior standard deviations, but by up to $0.72$ (BDI6--BDI5). When the OMRF holds, the maximum likelihood and maximum pseudo-likelihood estimates differ little, so the shift in location is expected to be small in well-specified models and larger when the model does not fit the data well. The OMRF does not fit the BDI-II responses well (Section~\ref{sec:application}), which may also be why the standard deviations of \COREM\ are wider than the exact ones.

A chain of \COREM\ took $566$ seconds, against $161$ for \PLM\ and $1{,}647$ for \EXM. The cost of \EXM\ grows exponentially with $p$, so that the advantage of \COREM\ over \EXM\ increases with the size of the network.

\section{Simulation Study}
\label{sec:simulation}

In this section, we compare \PLM\ (Section~\ref{subsec:overconfidence}) and \COREM\ (Section~\ref{sec:core-moms}) across network sizes, densities and sample sizes. We assess their agreement with the reference posterior of the graph and of the interactions, their recovery of the true graph and their computational cost. \COREM\ uses the model-based GHW covariance $\bm{\Sigma}_{\GHW}$~\eqref{eq:ghw-mc} in its rescaling matrix, and both samplers share the moves and the phases of Section~\ref{sec:edge-selection} and the priors of Section~\ref{subsec:spike-and-slab}. The same samplers, reference posterior and metrics are used in the empirical application (Section~\ref{sec:application}).

\subsection{Reference Posterior}
\label{subsec:reference}

With the computing resources available to us, exact sampling was feasible up to $p = 10$, but too slow for the replications of the simulation study. The reference of the study is therefore \DMHM, the sampler of Section~\ref{sec:edge-selection} with the full log-likelihood and the ratio of normalizing constants estimated from $L = 50\,n$ auxiliary draws (Appendix~\ref{app:dmh}). We check \DMHM\ against \EXM\ at $p = 10$ on $30$ data sets, with two chains each and $L \in \{10\,n, 20\,n, 50\,n, 100\,n\}$, and at $p = 20$, where \EXM\ cannot run, \DMHM\ with $L = 50\,n$ against $L = 100\,n$ on $150$ data sets, with two chains each. The PIPs of \DMHM\ with $L = 50\,n$ agree with those of \EXM\ at $p = 10$, and with those obtained with $L = 100\,n$ at $p = 20$, within the Monte Carlo error of the chains (Appendix~\ref{app:dmh}).

\subsection{Data, Design and Setup}
\label{subsec:data-design-setup}

\paragraph{Data-generating parameters.} We estimate the data-generating parameters from empirical data, the responses of $468$ adults to the $21$ items of the BDI-II \citep{Beck1996,Everaert2019}. For a network of size $p$, we draw $p$ of the items at random, generate a random graph on them, and set the thresholds and the interactions of the present edges to the mode of the pseudo-posterior of the observed responses to these items, with the absent interactions fixed at zero and the priors of Section~\ref{subsec:spike-and-slab}. Data sets are simulated from the resulting OMRF with a Gibbs sampler, as $n$ independent chains of $5{,}000$ iterations from random starting states. A data set is drawn again whenever some category of some variable is not observed. The model that the samplers fit is therefore correctly specified in every condition.

\paragraph{Design.} The design crosses three factors (Table~\ref{tab:design}): (i) the number of variables, $p \in \{10, 15, 20\}$; (ii) the density of the network, $d \in \{0.05, 0.10, 0.25, 0.50, 0.70, 0.95\}$, with the number of present edges fixed at $dK$, rounded to the nearest integer, and their positions drawn at random \citep[Erd\H{o}s--R\'enyi graphs;][]{Renyi1959}, so that even the extreme densities leave at least two present and two absent edges; (iii) the number of observations per parameter of the full model, $r \in \{2, 4, 8\}$, with $n = r\,(3p + K)$, where $3p$ is the number of thresholds. A single rule for all $p$ makes the sample sizes comparable across network sizes, and $r = 2$ is close to the empirical application, with about $1.7$ observations per parameter (Section~\ref{sec:application}). This design gives $54$ conditions. In each condition, we generate $10$ data-generating models (item subsets, graphs and parameters) and $10$ data sets from each (that is $5{,}400$ data sets in total). Because the parameters are estimated from the data, the present edges get weaker as the network becomes denser or larger (for instance, the median $|\theta_{ij}|$ of the present edges, averaged over the data-generating models, is $0.67$ at $p = 10$ and $d = 0.05$, and $0.13$ at $p = 20$ and $d = 0.95$). Therefore, density and edge strength move together, and we also report the edge-level results by the true $|\theta_{ij}|$ and by the reference PIP (Appendix~\ref{app:simulation-results}).

\begin{table}[t]
\centering
\caption{Sample sizes $n = r\,(3p + K)$ of the simulation study.}
\label{tab:design}
\begin{tabular}{rrrrrr}
\toprule
$p$ & $K$ & $3p + K$ & $r = 2$ & $r = 4$ & $r = 8$ \\
\midrule
10 &  45 &  75 & 150 &  300 &  600 \\
15 & 105 & 150 & 300 &  600 & 1200 \\
20 & 190 & 250 & 500 & 1000 & 2000 \\
\bottomrule
\end{tabular}
\end{table}

\paragraph{Computational setup.} All samplers run one chain per data set with the priors of Section~\ref{subsec:spike-and-slab}, a burn-in of $15{,}500$ iterations ($500$ of MALA and $7{,}250$ of FisherMALA on the full network, then $7{,}750$ of edge selection) and $20{,}000$ kept iterations without thinning. The rescaling matrices of \COREM\ are built from $10^5$ simulated patterns. We ran the experiments on the Dutch national supercomputer Snellius (\url{https://www.surf.nl/en/dutch-national-supercomputer-snellius}). The data sets were analyzed in parallel, one per core, and the reference, \PLM\ and \COREM\ ran one after the other on each data set, and on the same node. The R \citep{R} code for all experiments is available at \zenodorepo.

\subsection{Evaluation Metrics}
\label{subsec:metrics}

We compare each sampler with the reference posterior and with the true structure, and we compare their computational costs. We group the evaluation metrics into three classes: (i) the agreement with the reference posterior, in the inclusion probabilities, measured by their error against the reference and by the bias of the log inclusion odds, and in the continuous part, measured by the ratio of the posterior standard deviations given edge inclusion; (ii) the recovery of the true graph, measured by the sensitivity and specificity of the median probability graph \citep{BarbieriBerger2004}, and (iii) computational efficiency, measured by the run time and the effective samples per second. All metrics are computed per data set and summarized by their median over the data sets of a condition, with the first and third quartiles as a measure of spread. Further metrics are defined in Appendix~\ref{app:simulation-results}.

For edge $k = 1, \dots, K$, let $\rho_k$ be the PIP of a sampler, $\rho_k^{\mathrm{ref}}$ that of the reference posterior, and $\gamma_k^{\mathrm{true}}$ the true indicator, with $K_1$ and $K_0$ the numbers of present and absent edges, respectively. 

\paragraph{Agreement with the reference posterior.} For the inclusion probabilities, we use two metrics.
\begin{itemize}[nosep]
  \item \emph{Mean absolute PIP error}: the average distance between the PIPs of a sampler and those of the reference,
  \[
    \mathrm{MAE} = \frac{1}{K}\sum_{k} |\rho_k - \rho_k^{\mathrm{ref}}|.
  \]
  \item \emph{Log-odds bias}: the average error of the log inclusion Bayes factor, separately on the edges that are absent ($g = 0$) and present ($g = 1$) in the truth,
  \[
    \mathrm{LOB}_g = \frac{1}{K_g}\sum_{k:\,\gamma_k^{\mathrm{true}} = g}
      \left\{\log\frac{\tilde\rho_k}{1 - \tilde\rho_k} - \log\frac{\tilde\rho_k^{\mathrm{ref}}}{1 - \tilde\rho_k^{\mathrm{ref}}}\right\},
  \]
  where $\tilde\rho$ denotes a PIP truncated to $[0.005, 0.995]$, keeping the log-odds finite when a PIP is $0$ or $1$. Since the prior inclusion odds are one, $\log\{\tilde\rho_k/(1 - \tilde\rho_k)\}$ is the log inclusion Bayes factor of edge $k$, and positive values of $\mathrm{LOB}_g$ mean that a sampler overstates the evidence for edges.
\end{itemize}

For the continuous part, consider an interaction $\theta_k$ and let $s_k$ denote its posterior standard deviation given inclusion under a competing method, and $s_k^{\mathrm{ref}}$ that under the reference posterior. The \emph{SD ratio} is the median of $s_k / s_k^{\mathrm{ref}}$ over the interactions in $\mathcal{K} = \{k : \rho_k > 0.1,\ \rho_k^{\mathrm{ref}} > 0.1\}$, for which both standard deviations can be estimated reliably. Values below $1$ mean that a sampler is overconfident.

\paragraph{Graph recovery.} Let $\hat\gamma_k = \mathcal{I}(\rho_k > 0.5)$ denote the indicator of edge $k$ in the median probability graph of a sampler. We report the sensitivity (SEN) and the specificity (SPE) of this graph,
\[
  \mathrm{SEN} = \frac{1}{K_1}\sum_{k:\,\gamma_k^{\mathrm{true}} = 1} \hat\gamma_k, \qquad
  \mathrm{SPE} = \frac{1}{K_0}\sum_{k:\,\gamma_k^{\mathrm{true}} = 0} (1 - \hat\gamma_k),
\]
the proportions of present edges that are included and of absent edges that are excluded. Because many present edges of the data-based truths are weak, even the reference posterior does not recover the true graph exactly. Therefore, the graph recovery of a sampler is judged against that of the reference: a sampler that does better than the reference on one of these metrics, as an overconfident sampler can on sensitivity, is not more accurate.

\paragraph{Computational efficiency.} Let $t$ denote the run time of a sampler on a data set, including the computation of the rescaling ingredients. We report $t$ and the effective samples per second, $\mathrm{ESS}/t$. The effective sample size (ESS; \citealp{Plummer2006}) is averaged over the indicators of the uncertain edges that switch at least once and over the interactions, and $\mathrm{ESS}/t$ is computed separately for the two. The uncertain edges are those with $0.05 < \rho_k^{\mathrm{ref}} < 0.95$, that is, with a reference inclusion Bayes factor~\eqref{eq:inclusion-bf} between $1/19$ and $19$, below the strong evidence of \citet{KassRaftery1995}. All samplers of a data set, including the reference, run on the same machine, so that their values can be compared.

\subsection{Results}
\label{subsec:simulation-results}

Unless stated otherwise, numbers are medians over the data sets of a $(p, r)$ group, pooled over the six densities, and the tables give the first and third quartiles. The figures show the medians by density, with bands from the first to the third quartile.

\begin{figure}[tp]
\centering
\def\svgwidth{0.9\textwidth}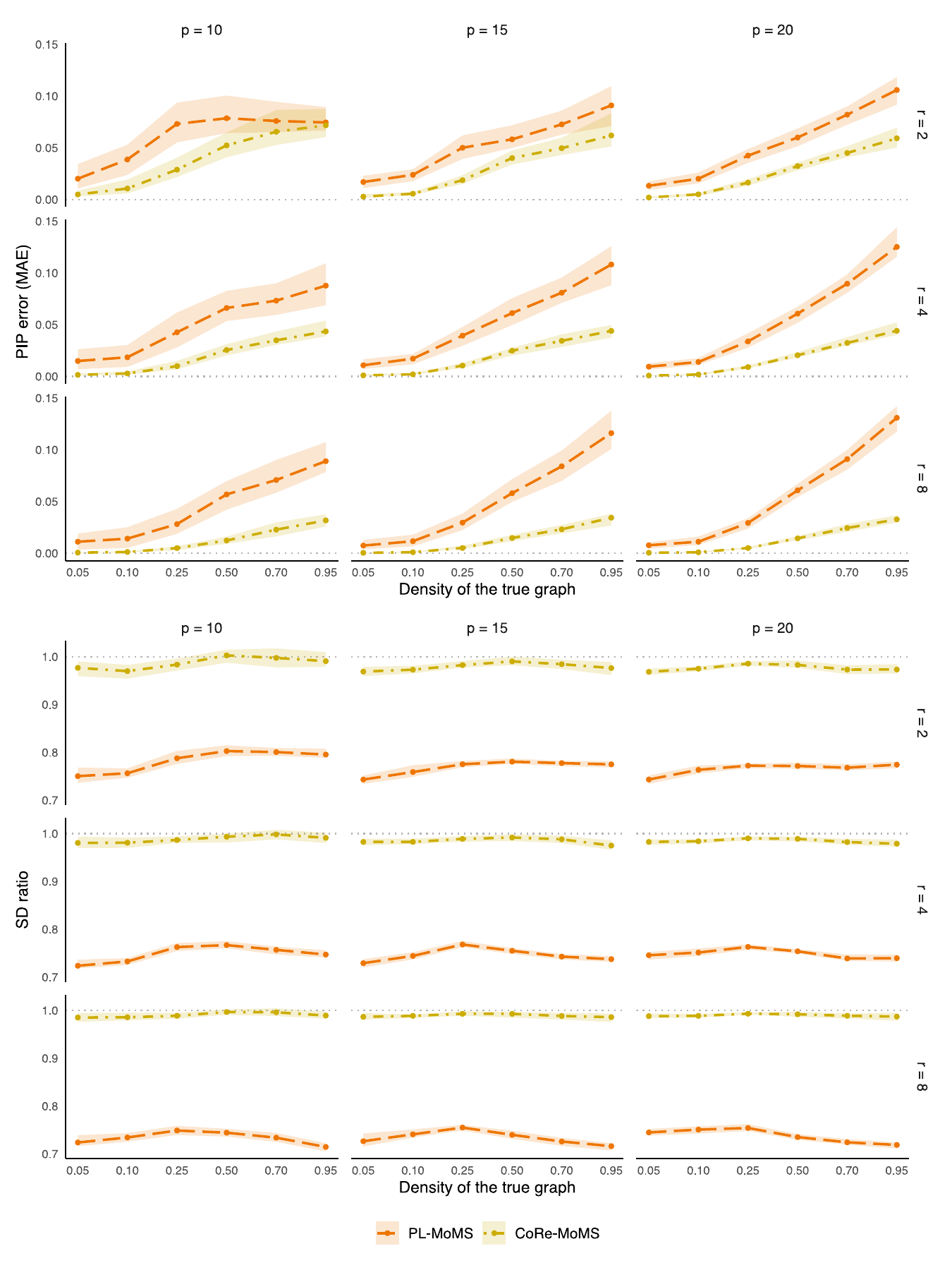
\caption{Accuracy of the samplers against \DMHM. \textit{Top}: mean absolute PIP error. \textit{Bottom}: median ratio of the posterior standard deviations of the interactions given inclusion. \textit{Lines}: median over the data sets, by density of the true graph. \textit{Bands}: first to third quartile. \textit{Columns}: number of variables $p$. \textit{Rows}: observations per parameter $r$. \textit{Dotted horizontal line}: no difference from \DMHM.}
\label{fig:accuracy}
\end{figure}

\paragraph{Agreement with the reference posterior.} The inclusion probabilities of \COREM\ are much closer to the reference than those of \PLM. Figure~\ref{fig:accuracy} (top) shows the mean absolute PIP error against \DMHM. \PLM\ has the larger error in every condition, and its error decreases much less with the sample size: at $p = 10$, as $r$ goes from $2$ to $8$, from $0.066$ to $0.043$, against $0.039$ to $0.008$ for \COREM. All errors grow with the density of the true graph. Table~\ref{tab:inclusion} gives the values pooled over the densities.

\begin{table}[t]
\centering
\footnotesize
\setlength{\tabcolsep}{3pt}
\caption{Inclusion against DMH-MoMS: mean absolute PIP error (MAE), and bias of the log inclusion odds on absent ($\mathrm{LOB}_0$) and on present ($\mathrm{LOB}_1$) edges. Median over the data sets of each $(p, r)$ group, pooled over the six densities, with the first and third quartile in parentheses.}
\label{tab:inclusion}
\begin{tabular}{rrlccc}
\toprule
$p$ & $r$ & Method & $\mathrm{MAE}$ & $\mathrm{LOB}_0$ & $\mathrm{LOB}_1$ \\
\midrule
10 & 2 & PL-MoMS & 0.066 (0.040, 0.085) & 0.30 (0.03, 0.54) & 0.78 (0.28, 1.62) \\
 &  & CoRe-MoMS & 0.039 (0.014, 0.063) & $-$0.04 ($-$0.20, 0.06) & $-$0.33 ($-$0.51, $-$0.02) \\
\cmidrule(lr){2-6}
 & 4 & PL-MoMS & 0.051 (0.023, 0.076) & 0.24 (0.08, 0.44) & 0.61 (0.30, 0.90) \\
 &  & CoRe-MoMS & 0.018 (0.004, 0.035) & $-$0.03 ($-$0.12, 0.03) & $-$0.12 ($-$0.23, 0.00) \\
\cmidrule(lr){2-6}
 & 8 & PL-MoMS & 0.043 (0.018, 0.072) & 0.25 (0.11, 0.41) & 0.52 (0.00, 0.76) \\
 &  & CoRe-MoMS & 0.008 (0.001, 0.022) & $-$0.01 ($-$0.06, 0.02) & $-$0.05 ($-$0.12, 0.00) \\
\midrule
15 & 2 & PL-MoMS & 0.052 (0.026, 0.074) & 0.22 ($-$0.01, 0.37) & 0.58 (0.35, 0.91) \\
 &  & CoRe-MoMS & 0.028 (0.006, 0.050) & $-$0.05 ($-$0.20, 0.03) & $-$0.23 ($-$0.32, $-$0.04) \\
\cmidrule(lr){2-6}
 & 4 & PL-MoMS & 0.048 (0.019, 0.081) & 0.23 (0.11, 0.36) & 0.66 (0.44, 0.84) \\
 &  & CoRe-MoMS & 0.017 (0.003, 0.033) & $-$0.03 ($-$0.11, 0.01) & $-$0.12 ($-$0.18, 0.00) \\
\cmidrule(lr){2-6}
 & 8 & PL-MoMS & 0.043 (0.015, 0.085) & 0.25 (0.14, 0.39) & 0.59 (0.00, 0.87) \\
 &  & CoRe-MoMS & 0.009 (0.001, 0.023) & $-$0.01 ($-$0.05, 0.01) & $-$0.03 ($-$0.09, 0.00) \\
\midrule
20 & 2 & PL-MoMS & 0.051 (0.023, 0.082) & 0.22 (0.09, 0.32) & 0.63 (0.48, 0.79) \\
 &  & CoRe-MoMS & 0.024 (0.005, 0.044) & $-$0.05 ($-$0.16, 0.02) & $-$0.19 ($-$0.27, $-$0.04) \\
\cmidrule(lr){2-6}
 & 4 & PL-MoMS & 0.049 (0.016, 0.089) & 0.24 (0.16, 0.33) & 0.65 (0.37, 0.90) \\
 &  & CoRe-MoMS & 0.015 (0.002, 0.032) & $-$0.02 ($-$0.08, 0.01) & $-$0.07 ($-$0.14, 0.00) \\
\cmidrule(lr){2-6}
 & 8 & PL-MoMS & 0.044 (0.014, 0.091) & 0.26 (0.18, 0.39) & 0.62 (0.07, 0.98) \\
 &  & CoRe-MoMS & 0.009 (0.001, 0.024) & $-$0.01 ($-$0.03, 0.01) & $-$0.02 ($-$0.07, 0.00) \\
\bottomrule
\end{tabular}
\end{table}

The bias of the log inclusion odds shows the direction of the error (Table~\ref{tab:inclusion}, and Figure~\ref{fig:logodds} in the Appendix). \PLM\ overstates the evidence for inclusion on absent and on present edges, and this bias does not vanish as $r$ grows. \COREM\ instead understates the evidence at $r = 2$, mostly on present edges, and its bias is close to zero at $r = 8$. Both samplers differ most from the reference on the edges with an intermediate reference PIP, where the PIPs of \PLM\ are above the reference and those of \COREM\ slightly below it (Figure~\ref{fig:edge-pip} in the Appendix).

\COREM\ also reproduces the posterior uncertainty of the interactions better than \PLM\ (Figure~\ref{fig:accuracy}, bottom, and Table~\ref{tab:continuous} in the Appendix). The posterior standard deviations of \PLM\ are about a quarter too small at every $r$ (SD ratio $0.73$ to $0.79$), whereas those of \COREM\ are close to those of the reference ($0.98$ to $0.99$). Unlike the PIP errors, neither ratio changes much with the density of the true graph.

\begin{figure}[tp]
\centering
\def\svgwidth{0.9\textwidth}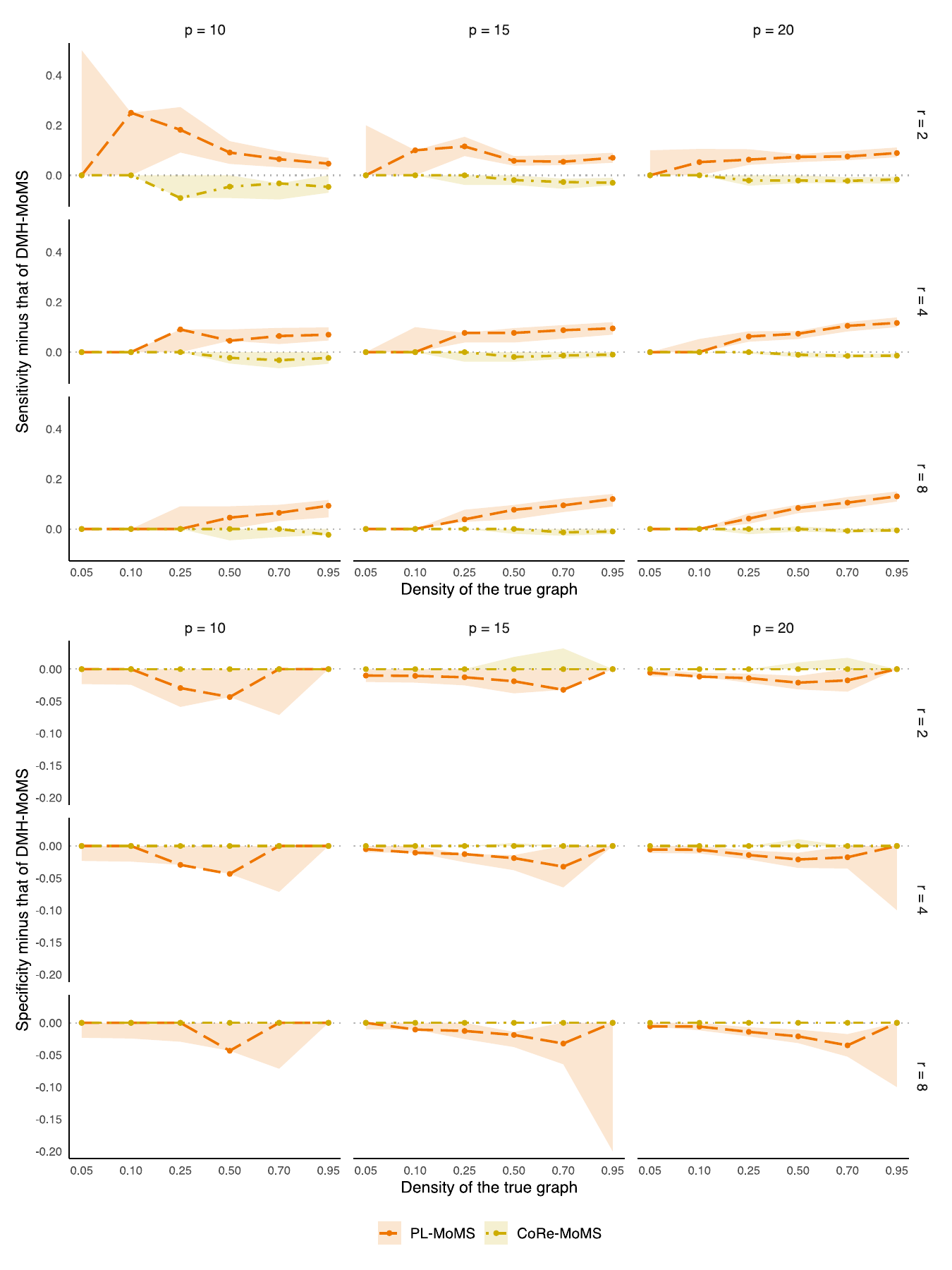
\caption{Graph recovery of the median probability graph relative to \DMHM. \textit{Top}: sensitivity minus that of \DMHM, computed per data set. \textit{Bottom}: specificity minus that of \DMHM. \textit{Lines}: median over the data sets, by density of the true graph. \textit{Bands}: first to third quartile. \textit{Columns}: number of variables $p$. \textit{Rows}: observations per parameter $r$. \textit{Dotted horizontal line}: no difference from \DMHM.}
\label{fig:recovery-difference}
\end{figure}

\paragraph{Graph recovery.} Figure~\ref{fig:recovery-difference} gives the sensitivity and the specificity of the median probability graph minus those of \DMHM, computed per data set. \PLM\ has higher sensitivity than the reference, and in many conditions also lower specificity. Both follow from its inflated inclusion probabilities, so the higher sensitivity is not a gain in accuracy. The sensitivity of \COREM\ is the same as that of the reference or slightly below it, and its specificity is the same (Table~\ref{tab:recovery} in the Appendix).

\begin{figure}[tp]
\centering
\def\svgwidth{0.9\textwidth}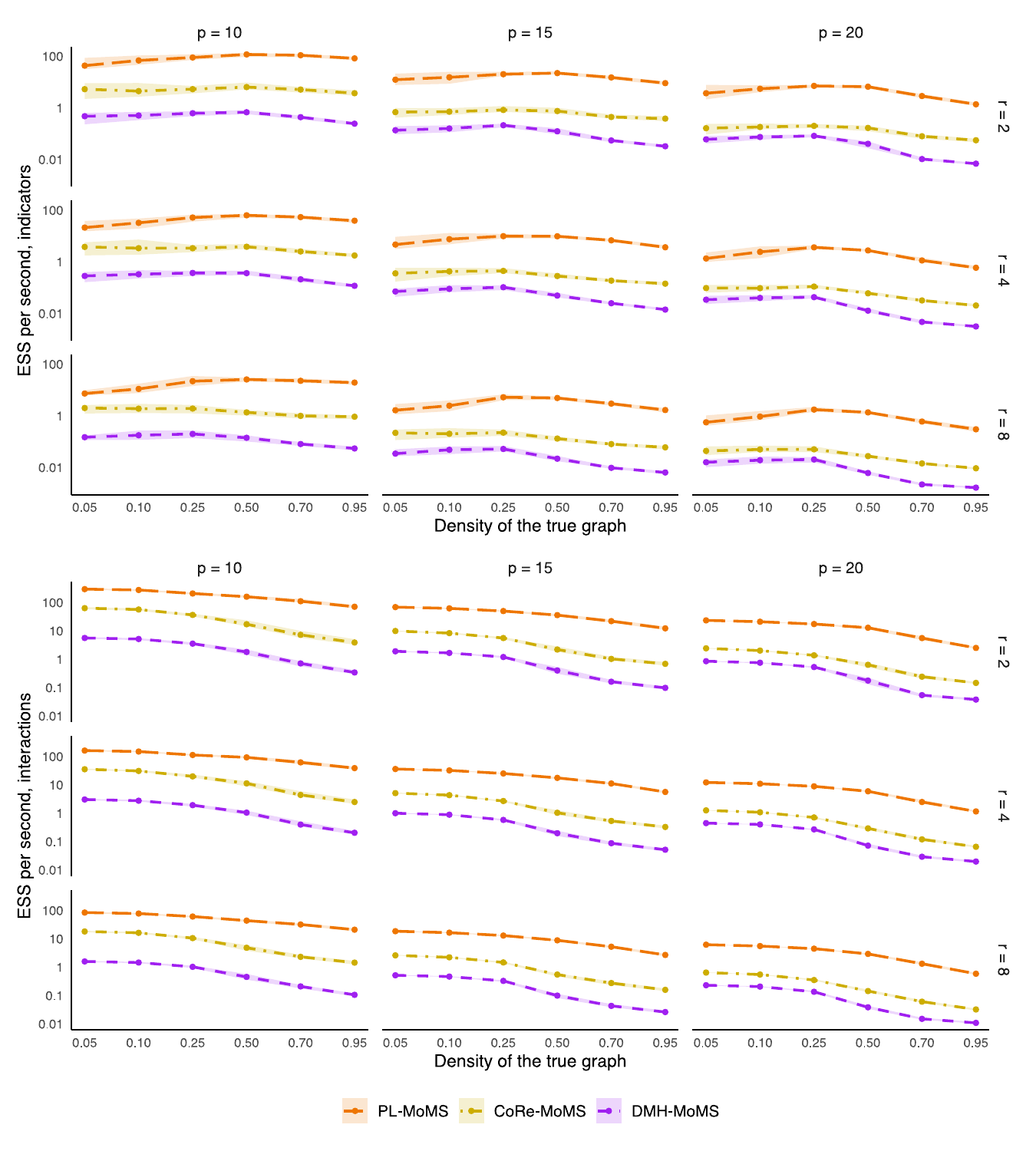
\caption{Effective samples per second of the inclusion indicators (top) and the interactions (bottom), by density of the true graph, on a logarithmic scale, with \DMHM\ included. \textit{Lines}: median over the data sets. \textit{Bands}: first to third quartile. \textit{Columns}: number of variables $p$. \textit{Rows}: observations per parameter $r$.}
\label{fig:ess-per-second}
\end{figure}

\paragraph{Computational efficiency.} A chain of $35{,}500$ iterations (burn-in included) takes \DMHM\ between $39$ and $155$ minutes at $p = 10$, between $123$ and $497$ minutes at $p = 15$, and between $284$ and $1{,}143$ minutes at $p = 20$ (Table~\ref{tab:efficiency-time}). \PLM\ needs $2\%$ to $4\%$ of this time. \COREM\ needs about $10\%$ at $p = 10$, $22\%$ to $23\%$ at $p = 15$ and $40\%$ at $p = 20$. Its cost grows faster with $p$ than that of \PLM, because an edge move of \COREM\ evaluates the conditionals of all $p$ variables, and one of \PLM\ evaluates those of the two variables of the edge. In effective samples per second, \COREM\ is more efficient than \DMHM\ in every condition, and \PLM\ than \COREM\ (Figure~\ref{fig:ess-per-second}). For all three samplers, the effective samples per second decrease with $r$, and those of the interactions also with the density.

\begin{table}[t]
\centering
\footnotesize
\setlength{\tabcolsep}{2pt}
\caption{Run time in minutes of the samplers (15,500 burn-in and 20,000 kept iterations), including the DMH-MoMS reference. Median over the data sets of each $(p, r)$ group, pooled over the six densities, with the first and third quartile in parentheses.}
\label{tab:efficiency-time}
\begin{tabular}{rrccc}
\toprule
$p$ & $r$ & DMH-MoMS & PL-MoMS & CoRe-MoMS \\
\midrule
10 & 2 & 38.6 (38.2, 39.0) & 0.89 (0.86, 0.93) & 3.71 (3.62, 3.83) \\
 & 4 & 77.1 (76.3, 77.9) & 1.70 (1.64, 1.79) & 7.32 (7.07, 7.62) \\
 & 8 & 155 (153, 156) & 3.33 (3.21, 3.47) & 14.8 (14.1, 15.5) \\
\midrule
15 & 2 & 123 (122, 125) & 4.16 (3.92, 4.30) & 27.3 (25.7, 28.0) \\
 & 4 & 248 (245, 252) & 8.30 (7.70, 8.68) & 56.8 (52.5, 58.9) \\
 & 8 & 497 (491, 504) & 16.6 (15.4, 17.5) & 114 (106, 120) \\
\midrule
20 & 2 & 284 (279, 287) & 12.4 (11.8, 13.2) & 114 (109, 121) \\
 & 4 & 569 (560, 576) & 25.0 (23.3, 27.0) & 230 (218, 249) \\
 & 8 & 1143 (1130, 1155) & 50.2 (46.3, 55.0) & 467 (434, 510) \\
\bottomrule
\end{tabular}
\end{table}

\section{Empirical Application}
\label{sec:application}

In this section, we apply the samplers to the responses of $n = 468$ adults to all $21$ items of the BDI-II \citep{Beck1996,Everaert2019}, which include the seven items of the running example (Section~\ref{subsec:overconfidence}).

\subsection{Data, Model and Reference Posterior}
\label{subsec:application-data}

Each item is measured on a four-point Likert scale, with higher scores indicating more severe symptoms. Of the respondents, $47$ ($10\%$) report no symptom on any item. The OMRF of the $p = 21$ items has $273$ parameters in total ($63$ thresholds and $K = 210$ interactions), so that there are about $1.7$ observations per parameter of the full model, fewer than in any condition of the simulation study. Exact inference is infeasible, since the normalizing constant sums over $4^{21} \approx 4.4 \times 10^{12}$ possible response patterns. The reference is therefore \DMHM\ (Section~\ref{subsec:reference}), here with $L = 100\,n$ auxiliary draws. We compare it with \PLM\ and \COREM, with the priors of Section~\ref{subsec:spike-and-slab}. The reference uses $5$ Gibbs iterations per auxiliary draw, and we also run it with $L = 50\,n$, the setting of the simulation study. Each of the four samplers runs four chains, with the burn-in and the number of kept iterations of the simulation study. The PIPs of a sampler are averaged over its chains, and the posterior means and standard deviations are computed from its pooled draws. The four chains of the reference agree well on the parameters, with a largest $\hat{R}$ of $1.03$. They agree less on some edges: for $15$ of the $210$ edges, the highest and the lowest of the four inclusion probabilities differ by more than $0.1$ (Table~\ref{tab:application-convergence} in the Appendix).

\subsection{Results}
\label{subsec:application-results}

\begin{figure}[tp]
\centering
\def\svgwidth{\textwidth}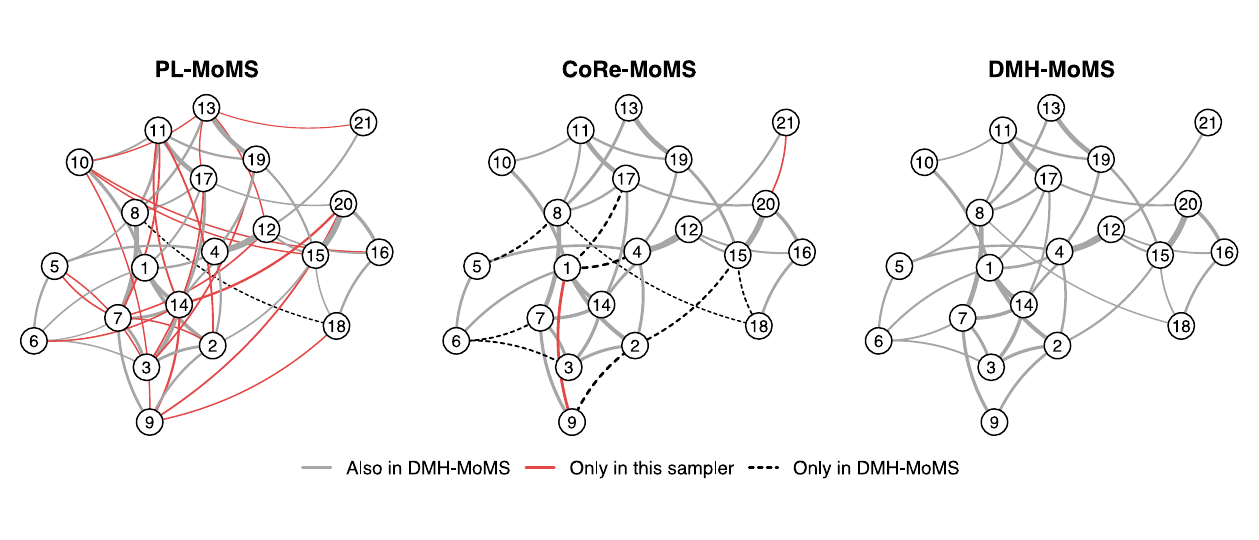
\caption{Median probability graphs of \PLM, \COREM\ and the reference in the empirical application. Nodes are the items, numbered as in the BDI-II, and have the same positions in the three graphs, following the layout of the reference posterior. \textit{Gray}: edges also in the graph of the reference. \textit{Red}: edges only in the graph of the sampler. \textit{Dashed black}: edges only in the graph of the reference. The width of an edge increases with the absolute posterior mean of its interaction.}
\label{fig:application-networks}
\end{figure}

\begin{figure}[tp]
\centering
\def\svgwidth{0.75\textwidth}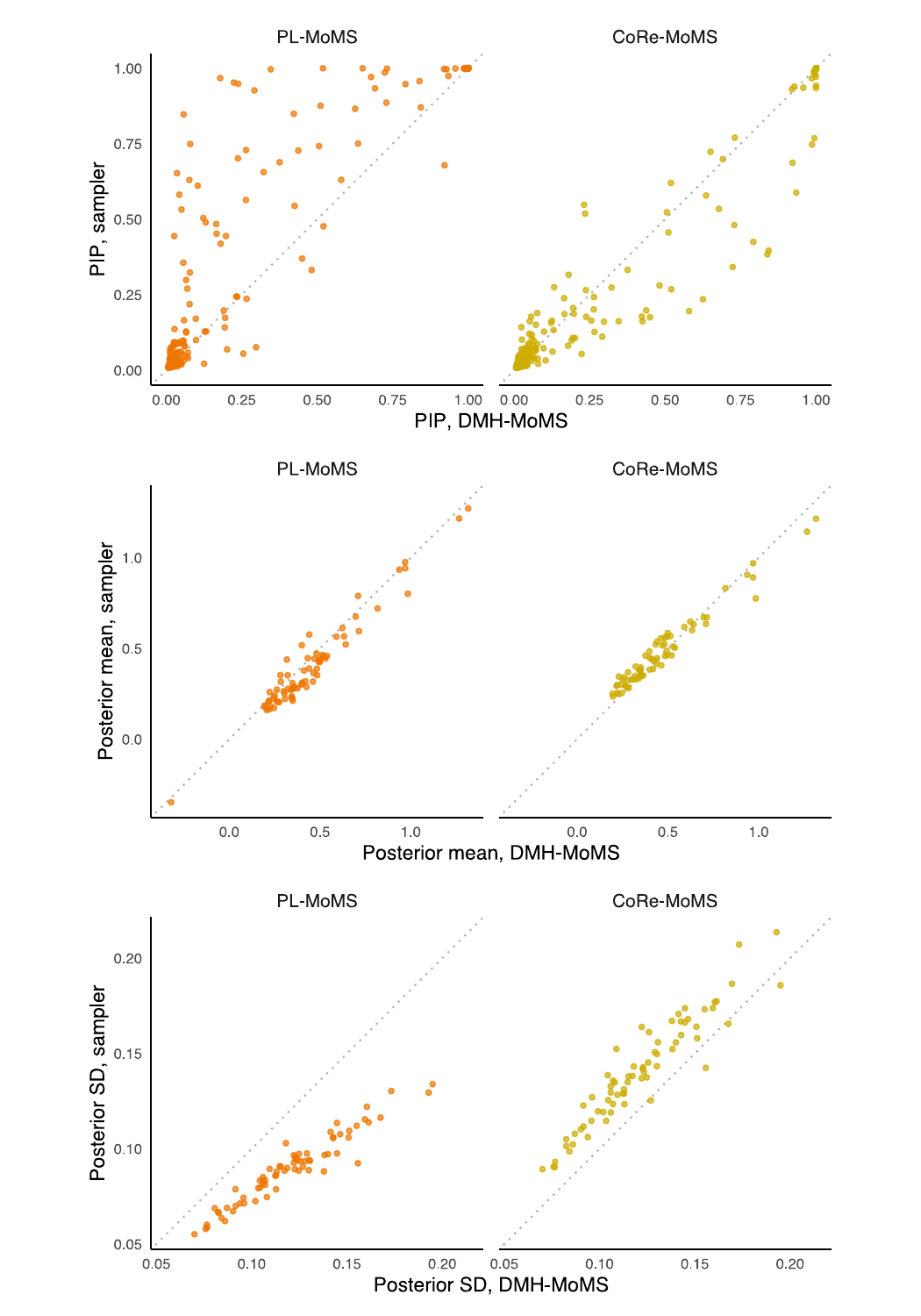
\caption{Agreement with the reference posterior in the empirical application. \textit{Top}: PIPs of the edges. \textit{Middle} and \textit{bottom}: posterior means and standard deviations of the interactions given inclusion, for the interactions with a PIP above $0.1$ under both the sampler and the reference. \textit{Horizontal axes}: \DMHM\ with $L = 100\,n$. \textit{Dotted line}: equality.}
\label{fig:application-agreement}
\end{figure}

\paragraph{Inclusion probabilities.} Table~\ref{tab:application-agreement} and Figures~\ref{fig:application-networks} and~\ref{fig:application-agreement} compare the samplers with the reference. Since there is no true graph, we report the mean difference of the log inclusion odds from those of the reference over all edges (LOD), with the PIPs truncated as in Section~\ref{subsec:metrics}. As a measure of Monte Carlo noise, we also compare two chains of the reference with its other two. The run with $L = 50\,n$ differs from the reference by less than this noise comparison (mean absolute PIP error $0.007$ against $0.011$). \COREM\ is much closer to the reference than \PLM, with an error of $0.052$ against $0.099$, although both are well above the noise. \PLM\ overstates the evidence for edges (LOD $0.68$): its median probability graph has $61$ edges against $41$ for the reference, with $21$ added and $1$ removed. \COREM\ shows the opposite (LOD $-0.07$): its graph has $34$ edges, with $9$ removed and $2$ added (Table~\ref{tab:application-decisions} in the Appendix).

\paragraph{Interactions.} The posterior means of the interactions under both samplers are close to those of the reference (Figure~\ref{fig:application-agreement}, middle). Their standard deviations are not. Those of \PLM\ are too small (SD ratio $0.76$), as in the simulation study. Those of \COREM\ are larger ($1.17$), unlike in the simulation study, where its SD ratio was $0.98$ to $0.99$.

\paragraph{Model fit.} In the simulation study the data come from the model, whereas the observed responses to the BDI-II do not fit it well. We assess this with a posterior predictive check \citep{GelmanEtAl1996} based on the draws of the reference. For each draw, we simulate respondents from the model of the draw and take the proportion of them whose answers are less probable than those of an observed respondent. The mean of this share over the draws is the posterior predictive $p$-value of that respondent. If the model holds, these values are roughly uniform. Here, $15\%$ of the respondents have a $p$-value below $0.05$ and $20\%$ a $p$-value above $0.95$, against $5\%$ and $7\%$ for data simulated from the model (Figure~\ref{fig:application-fit} in the Appendix). In particular, the model gives $0.2\%$ of respondents without any symptom, against $10\%$ observed. The respondents with a $p$-value below $0.05$, in contrast, report many symptoms, and almost all of them give the highest answer on at least one item. On the data simulated from the model, \COREM\ agrees with \DMHM\ again, with an SD ratio of $0.975$ and a mean absolute PIP difference of $0.007$ (Appendix~\ref{app:application}). This suggests that the wider posterior of \COREM\ on the observed data is due to the misfit of the model, and that \COREM\ approximates the reference best when the model is adequate for the data. The misfit concerns the reference as well, since its conclusions are also conditional on the OMRF.

\paragraph{Computational efficiency.} A chain of \COREM\ takes about a fifth of the run time of the reference ($117$ against $577$ minutes), and a chain of \PLM\ about $2\%$ ($13$ minutes). In effective samples per second, \COREM\ is about eight times as efficient as the reference for the indicators and six times for the interactions (Table~\ref{tab:application-efficiency}).

\begin{table}[t]
\centering
\footnotesize
\setlength{\tabcolsep}{3pt}
\caption{Empirical application (BDI-II, $p = 21$, $n = 468$): agreement with the reference posterior, DMH-MoMS with $L = 100n$. Mean absolute PIP error (MAE), mean difference of the log inclusion odds (LOD), SD ratio of the interactions, edges of the median probability graph and the edges it adds to and removes from that of the reference. The last row compares two chains of the reference with its other two.}
\label{tab:application-agreement}
\begin{tabular}{lrrrrrr}
\toprule
Method & MAE & LOD & SD ratio & Edges & Added & Removed \\
\midrule
PL-MoMS & 0.099 & 0.68 & 0.76 & 61 & 21 & 1 \\
CoRe-MoMS & 0.052 & $-$0.07 & 1.17 & 34 & 2 & 9 \\
DMH-MoMS ($L = 50n$) & 0.007 & 0.02 & 1.00 & 42 & 1 & 0 \\
Reference, two against two chains & 0.011 & 0.00 & 1.00 & 40 & 2 & 2 \\
DMH-MoMS ($L = 100n$, reference) &  &  &  & 41 &  &  \\
\bottomrule
\end{tabular}
\end{table}

\begin{table}[t]
\centering
\footnotesize
\setlength{\tabcolsep}{3pt}
\caption{Empirical application: run time of one chain in minutes (15,500 burn-in and 20,000 kept iterations) and effective sample size per second of the indicators of the uncertain edges ($\gamma$) and of the interactions ($\theta$). Medians over the four chains.}
\label{tab:application-efficiency}
\begin{tabular}{lrrr}
\toprule
Method & Time (min) & ESS/s, $\gamma$ & ESS/s, $\theta$ \\
\midrule
PL-MoMS & 12.6 & 2.722 & 6.732 \\
CoRe-MoMS & 116.6 & 0.076 & 0.223 \\
DMH-MoMS ($L = 50n$) & 284.9 & 0.018 & 0.077 \\
DMH-MoMS ($L = 100n$) & 577.1 & 0.009 & 0.039 \\
\bottomrule
\end{tabular}
\end{table}

\section{Discussion}
\label{sec:discussion}

The aim of this work was to make Bayesian edge selection for discrete Markov random fields both fast and reliable. The pseudo-likelihood already makes it fast, but it yields an overconfident posterior: the posterior standard deviations of the interactions are too small and the evidence for edges is overstated, and more observations do not remove this. \COREM\ corrects the curvature of the pseudo-likelihood with an affine map of its parameters inside the sampler, so that the correction also acts on the moves that select the edges. It brings the posterior of the parameters and of the graph close to that of the reference, at a fraction of the cost of the reference.

The accuracy of \COREM\ improves with the number of observations per parameter. At two observations per parameter, it understates the evidence for edges, mostly for present edges, and this nearly vanishes at eight. With few observations, the posterior means of its thresholds are also further from the reference than those of \PLM, although their posterior standard deviations are close to those of the reference. Its main strengths are the inclusion probabilities and the posterior standard deviations of the interactions, where it is closer to the reference than \PLM\ in every condition. The price is computing time. An edge move of \COREM\ evaluates the conditionals of all $p$ variables, and one of \PLM\ only those of two, so that \COREM\ takes roughly $p/2$ times as long as \PLM.

In the application, the graph of \COREM\ was much closer to that of the reference than the graph of \PLM, but the posterior standard deviations of its interactions were typically $17\%$ larger than those of the reference, which did not happen in the simulation study. The model does not fit these data well. On data simulated from a model fitted to them, \COREM\ agreed with the reference again, which suggests that the wider posterior is due to the misfit. The misfit shows in two groups of respondents that are larger than the model expects, those who report no or almost no symptom and those who report many, so that a single network may not describe them all. We therefore recommend checking the fit of the model, for instance with the simple posterior predictive check that we used. This check needs draws from the reference, and a check as cheap as \COREM\ itself would make \COREM\ usable without it.

Several limitations point to future work. First, the affine map corrects the curvature of the pseudo-likelihood but not the skewness of the posterior, which can matter when few respondents choose a category. A nonlinear map could improve on this, for instance a transformation of each coordinate that adds skewness, or a triangular transport map. Second, the rescaling matrix is dense, so that an edge move needs all $p$ conditionals. A diagonal matrix would bring the cost back to that of \PLM, but it can only rescale each parameter separately and leaves the correlations between the parameters as the pseudo-likelihood has them. A rescaling matrix whose inverse is made sparse, with zeros chosen from the graph selected during the burn-in and then kept fixed, could lower the cost while still adjusting the main correlations, but how well such an approximation works, in particular for graphs that differ from the burn-in graph, needs further study.

Third, the model assumes one network for all respondents. When groups are observed, \COREM\ could be extended to select group differences in the interactions, as in an analysis of variance for discrete Markov random fields. When the groups are not observed, they would have to be inferred together with their networks, for instance with a mixture of networks, or with a zero-inflated model for data such as symptom ratings from general population samples, in which many more respondents report no symptom at all than expected under the model.

In each of these extensions, the correction of the pseudo-likelihood would operate inside the sampler, where the edges are selected, which is the idea that \COREM\ builds on.

\section*{Acknowledgments}
G.A. and M.M. were supported by the European Union (ERC, BAYESIAN P-NETS, Grant No. 101040876). Views and opinions expressed are however those of the authors only and do not necessarily reflect those of the European Union or the European Research Council. Neither the European Union nor the granting authority can be held responsible for them.

\section*{Funding}
This work was supported by the European Union (ERC, BAYESIAN P-NETS, Grant No. 101040876).

\section*{Conflict of interest}
The authors declare no conflict of interest.

\section*{Data availability statement}
The BDI-II data analyzed in this paper are openly available from \citet{Everaert2019} on the Open Science Framework (\url{https://osf.io/37g64}). The R code for the simulation study, the running example and the application, and the results, are available at \zenodorepo.

\section*{Ethics statement}
The running example and the empirical application are secondary analyses of openly available data from \citet{Everaert2019}. No additional ethical approval was required for these analyses.

\section*{AI disclosure}
The authors used Claude (Anthropic, Opus 5.5, Sonnet 5.5 and Sonnet 5.6, through Claude Code) between October 2026 and December 2026 to support coding, to update the results tables and figures from the result files, to check the numbers reported in the manuscript, and to suggest edits to the wording of the main text and appendix. The authors designed the methods and studies, reran all the simulation code themselves, reviewed every suggested edit before applying it, and checked the results and numbers one by one against the output files. The AI did not influence the research design, the interpretation or the conclusions. The only data are open data (BDI-II, \citealp{Everaert2019}) and simulated data, so no confidential or identifiable human-subject data were shared. The authors take full responsibility for the content.

\clearpage
\bibliography{references.bib}

@article{Ising1925,
  title = {Beitrag zur Theorie des Ferromagnetismus},
  volume = {31},
  ISSN = {0044-3328},
  url = {http://dx.doi.org/10.1007/BF02980577},
  DOI = {10.1007/bf02980577},
  number = {1},
  journal = {Zeitschrift f\"{u}r Physik},
  publisher = {Springer Science and Business Media LLC},
  author = {Ising,  Ernst},
  year = {1925},
  month = feb,
  pages = {253–258}
}

@article{Besag1974,
  title = {Spatial Interaction and the Statistical Analysis of Lattice Systems},
  volume = {36},
  ISSN = {1467-9868},
  url = {http://dx.doi.org/10.1111/j.2517-6161.1974.tb00999.x},
  DOI = {10.1111/j.2517-6161.1974.tb00999.x},
  number = {2},
  journal = {Journal of the Royal Statistical Society Series B: Statistical Methodology},
  publisher = {Oxford University Press (OUP)},
  author = {Besag,  Julian},
  year = {1974},
  month = jan,
  pages = {192–225}
}

@book{Kindermann1980,
  title = {Markov Random Fields and Their Applications},
  ISBN = {9780821833810},
  ISSN = {0271-4132},
  url = {http://dx.doi.org/10.1090/conm/001},
  DOI = {10.1090/conm/001},
  journal = {Contemporary Mathematics},
  publisher = {American Mathematical Society},
  author = {Kindermann,  Ross and Snell,  J. Laurie},
  year = {1980}
}

@article{Mitchell1988,
  title = {Bayesian Variable Selection in Linear Regression},
  volume = {83},
  ISSN = {1537-274X},
  url = {http://dx.doi.org/10.1080/01621459.1988.10478694},
  DOI = {10.1080/01621459.1988.10478694},
  number = {404},
  journal = {Journal of the American Statistical Association},
  publisher = {Informa UK Limited},
  author = {Mitchell,  T. J. and Beauchamp,  J. J.},
  year = {1988},
  month = dec,
  pages = {1023–1032}
}

@misc{Lindsay1988,
  title = {Composite likelihood methods},
  ISSN = {0271-4132},
  url = {http://dx.doi.org/10.1090/conm/080/999014},
  DOI = {10.1090/conm/080/999014},
  journal = {Statistical Inference from Stochastic Processes},
  publisher = {American Mathematical Society},
  author = {Lindsay,  Bruce G.},
  year = {1988},
  pages = {221–239}
}

@article{Green1995,
  title = {Reversible jump Markov chain Monte Carlo computation and Bayesian model determination},
  volume = {82},
  ISSN = {1464-3510},
  url = {http://dx.doi.org/10.1093/biomet/82.4.711},
  DOI = {10.1093/biomet/82.4.711},
  number = {4},
  journal = {Biometrika},
  publisher = {Oxford University Press (OUP)},
  author = {Green,  Peter J.},
  year = {1995},
  pages = {711–732}
}

@book{lauritzen1996,
  author = {Lauritzen, Steffen L.},
  isbn = {0-19-852219-3},
  publisher = {Oxford University Press},
  title = {Graphical Models},
  year = 1996
}

@article{Petris2003,
  title = {A geometric approach to transdimensional markov chain monte carlo},
  volume = {31},
  ISSN = {1708-945X},
  url = {http://dx.doi.org/10.2307/3315857},
  DOI = {10.2307/3315857},
  number = {4},
  journal = {Canadian Journal of Statistics},
  publisher = {Wiley},
  author = {Petris,  Giovanni and Tardella,  Luca},
  year = {2003},
  month = dec,
  pages = {469–482}
}

@inproceedings{Murray2006,
title = "MCMC for doubly-intractable distributions",
author = "Iain Murray and Zoubin Ghahramani and MacKay, {David J. C.}",
year = "2006",
language = "English",
pages = "359--366",
booktitle = "Proceedings of the 22nd Annual Conference on Uncertainty in Artificial Intelligence (UAI-06)",
publisher = "AUAI Press",
}

@article{Gottardo2008,
  title = {Markov Chain Monte Carlo With Mixtures of Mutually Singular Distributions},
  volume = {17},
  ISSN = {1537-2715},
  url = {http://dx.doi.org/10.1198/106186008X386102},
  DOI = {10.1198/106186008x386102},
  number = {4},
  journal = {Journal of Computational and Graphical Statistics},
  publisher = {Informa UK Limited},
  author = {Gottardo,  Raphael and Raftery,  Adrian E},
  year = {2008},
  month = dec,
  pages = {949–975}
}

@article{Bouranis2017,
title = {Efficient Bayesian inference for exponential random graph models by correcting the pseudo-posterior distribution},
journal = {Social Networks},
volume = {50},
pages = {98-108},
year = {2017},
issn = {0378-8733},
doi = {https://doi.org/10.1016/j.socnet.2017.03.013},
url = {https://www.sciencedirect.com/science/article/pii/S0378873315301489},
author = {Lampros Bouranis and Nial Friel and Florian Maire},
}

@ARTICLE{Marsman2022,
  title     = "Objective Bayesian edge screening and structure selection for
               Ising networks",
  author    = "Marsman, M and Huth, K and Waldorp, L J and Ntzoufras, I",
  journal   = "Psychometrika",
  publisher = "Springer Science and Business Media LLC",
  volume    =  87,
  number    =  1,
  pages     = "47--82",
  month     =  mar,
  year      =  2022,
  copyright = "https://creativecommons.org/licenses/by/4.0",
  language  = "en"
}

@article{Miller2021,
  author  = {Jeffrey W. Miller},
  title   = {Asymptotic Normality, Concentration, and Coverage of Generalized Posteriors},
  journal = {Journal of Machine Learning Research},
  year    = {2021},
  volume  = {22},
  number  = {168},
  pages   = {1--53},
  url     = {http://jmlr.org/papers/v22/20-469.html}
}

@article{Marsman2025,
  title = {Bayesian Analysis of the Ordinal Markov Random Field},
  volume = {90},
  ISSN = {1860-0980},
  url = {http://dx.doi.org/10.1017/psy.2024.4},
  DOI = {10.1017/psy.2024.4},
  number = {1},
  journal = {Psychometrika},
  publisher = {Cambridge University Press (CUP)},
  author = {Marsman,  Maarten and van den Bergh,  Don and Haslbeck,  Jonas M. B.},
  year = {2025},
  month = jan,
  pages = {146–182}
}

@Manual{R-bgms,
  title  = {bgms: {B}ayesian Analysis of Graphical Models},
  author = {Maarten Marsman and Don {van den Bergh}},
  year   = {2026},
  note   = {R package version 0.2.0.0},
  url    = {https://CRAN.R-project.org/package=bgms}
}

@misc{Arena2026,
  author = {Arena, Giuseppe and Marsman, Maarten},
  title = {Bayesian Inference for Discrete {M}arkov Random Fields Through Coordinate Rescaling},
  year = {2026},
  eprint = {2601.17205},
  archivePrefix = {arXiv},
  primaryClass = {stat.ME},
  note = {arXiv:2601.17205v4}
}

@article{Liang_2010,
  author =        {Liang, F.},
  journal =       {Journal of Statistical Computation and Simulation},
  number =        {9},
  pages =         {1007--1022},
  title =         {A double {M}etropolis--{H}astings sampler for spatial
                   models with intractable normalizing constants},
  volume =        {80},
  year =          {2010},
  doi =           {10.1080/00949650902882162},
}

@article{Besag_1975,
  author =        {Besag, J.},
  journal =       {Journal of the Royal Statistical Society Series D
                   (The Statistician)},
  number =        {3},
  pages =         {179--195},
  title =         {Statistical Analysis of Non-Lattice Data},
  volume =        {24},
  year =          {1975},
  doi =           {10.2307/2987782},
}

@article{ChandlerBate2007,
  author =        {Chandler, Richard E. and Bate, Steven},
  journal =       {Biometrika},
  number =        {1},
  pages =         {167--183},
  title =         {Inference for clustered data using the independence loglikelihood},
  volume =        {94},
  year =          {2007},
  doi =           {10.1093/biomet/asm015},
}

@article{Godambe1960,
  author =        {V. P. Godambe},
  journal =       {The Annals of Mathematical Statistics},
  number =        {4},
  pages =         {1208--1211},
  title =         {{An optimum property of regular maximum likelihood estimation}},
  volume =        {31},
  year =          {1960},
  doi =           {10.1214/aoms/1177705693},
}

@article{ScottBerger2010,
  author =        {Scott, James G. and Berger, James O.},
  journal =       {The Annals of Statistics},
  number =        {5},
  pages =         {2587--2619},
  title =         {{B}ayes and Empirical-{B}ayes Multiplicity Adjustment in the Variable-Selection Problem},
  volume =        {38},
  year =          {2010},
  doi =           {10.1214/10-AOS792},
}

@inproceedings{Titsias2024,
  address =       {Red Hook, NY, USA},
  author =        {Titsias, Michalis K.},
  booktitle =     {Proceedings of the 37th International Conference on
                   Neural Information Processing Systems},
  publisher =     {Curran Associates Inc.},
  series =        {NIPS '23},
  title =         {Optimal preconditioning and {F}isher adaptive
                   {L}angevin sampling},
  year =          {2024},
}

@article{Bouranis2018,
  author =        {Bouranis, Lampros and Friel, Nial and Maire, Florian},
  journal =       {Journal of Computational and Graphical Statistics},
  month =         jun,
  number =        {3},
  pages =         {516–528},
  publisher =     {Informa UK Limited},
  title =         {Bayesian Model Selection for Exponential Random Graph
                   Models via Adjusted Pseudolikelihoods},
  volume =        {27},
  year =          {2018},
  doi =           {10.1080/10618600.2018.1448832},
  issn =          {1537-2715},
  url =           {http://dx.doi.org/10.1080/10618600.2018.1448832},
}

@article{Plummer2006,
  author =        {Martyn Plummer and Nicky Best and Kate Cowles and
                   Karen Vines},
  journal =       {R News},
  number =        {1},
  pages =         {7--11},
  title =         {CODA: Convergence Diagnosis and Output Analysis for
                   {MCMC}},
  volume =        {6},
  year =          {2006},
  url =           {https://journal.r-project.org/archive/},
}

@article{Ribatet2012,
  author    = {Ribatet, Mathieu and Cooley, Daniel and Davison, Anthony C.},
  title     = {Bayesian inference from composite likelihoods, with an application to spatial extremes},
  journal   = {Statistica Sinica},
  volume    = {22},
  pages     = {813--845},
  year      = {2012},
  publisher = {Institute of Statistical Science, Academia Sinica}
}

@article{Pauli2011,
  title={Bayesian composite marginal likelihoods},
  author={Pauli, Francesco and Racugno, Walter and Ventura, Laura},
  journal={Statistica Sinica},
  volume={21},
  number={1},
  pages={149--164},
  year={2011},
  publisher={Institute of Statistical Science, Academia Sinica},
  url={https://jstor.org}
}

@article{BarbieriBerger2004,
  author  = {Barbieri, Maria Maddalena and Berger, James O.},
  title   = {Optimal predictive model selection},
  journal = {The Annals of Statistics},
  volume  = {32},
  number  = {3},
  pages   = {870--897},
  year    = {2004},
  doi     = {10.1214/009053604000000238}
}

@article{LiangJin2013,
  author =        {Liang, Faming and Jin, Ick Hoon},
  journal =       {Neural Computation},
  number =        {8},
  pages =         {2199--2234},
  title =         {A {M}onte {C}arlo {M}etropolis--{H}astings algorithm for sampling from distributions with
                   intractable normalizing constants},
  volume =        {25},
  year =          {2013},
  doi =           {10.1162/NECO_a_00466},
}

@article{Borsboom2008,
  author =        {Borsboom, D.},
  journal =       {Journal of Clinical Psychology},
  number =        {9},
  pages =         {1089--1108},
  title =         {Psychometric perspectives on diagnostic systems},
  volume =        {64},
  year =          {2008},
  doi =           {10.1002/jclp.20503},
}

@article{CramerEtAl_2010_BBS,
  author =        {Cramer, A. O. J. and Waldorp, L. J. and
                   {van der Maas}, H. L. J. and Borsboom, D.},
  journal =       {Behavioral and Brain Sciences},
  number =        {2--3},
  pages =         {137--193},
  title =         {Comorbidity: {A} network perspective},
  volume =        {33},
  year =          {2010},
  doi =           {10.1017/S0140525X09991567},
}

@article{Dempster_1972,
  author =        {Dempster, A.P.},
  journal =       {Biometrics},
  pages =         {157--175},
  title =         {Covariance selection},
  volume =        {28},
  year =          {1972},
}

@article{ParkHaran_2018,
  author =        {Park, J. and Haran, M.},
  journal =       {Journal of the American Statistical Association},
  number =        {523},
  pages =         {1372--1390},
  title =         {Bayesian inference in the presence of intractable
                   normalizing constants},
  volume =        {113},
  year =          {2018},
  doi =           {10.1080/01621459.2018.1448824},
}

@article{Keetelaar2024,
  author =        {Keetelaar, Sara and Sekulovski, Nikola and
                   Borsboom, Denny and Marsman, Maarten},
  journal =       {advances.in/psychology},
  publisher =     {Advances.in Ltd.},
  title =         {Comparing maximum likelihood and maximum
                   pseudolikelihood estimators for the Ising model},
  volume =        {2},
  year =          {2024},
  doi =           {10.56296/aip00013},
  issn =          {2976-937X},
  url =           {http://dx.doi.org/10.56296/aip00013},
}

@inproceedings{SuggalaEtAl_2017_OrdinalTale,
  author =        {Suggala, A. S. and Yang, E. and Ravikumar, P.},
  booktitle =     {Proceedings of the 34th International Conference on
                   Machine Learning},
  editor =        {Precup, Doina and Teh, Yee Whye},
  journal =       {Proceedings of the 34th International Conference on
                   Machine Learning,},
  pages =         {3260--3269},
  publisher =     {PMLR},
  series =        {Proceedings of Machine Learning Research},
  title =         {Ordinal graphical models: {A} tale of two approaches},
  volume =        {70},
  year =          {2017},
}

@inproceedings{Huber1967,
  address =       {Berkeley, CA, USA},
  author =        {Peter J. Huber},
  booktitle =     {Proceedings of the Fifth Berkeley Symposium on
                   Mathematical Statistics and Probability},
  editor =        {N.M. LeCam and J. Neyman},
  publisher =     {University of California Press},
  title =         {The Behavior of Maximum Likelihood Estimates Under
                   Nonstandard Condition},
  year =          {1967},
}

@article{White1980,
  author =        {Halbert White},
  journal =       {Econometrica},
  number =        {4},
  pages =         {817--838},
  publisher =     {[Wiley, Econometric Society]},
  title =         {A Heteroskedasticity-Consistent Covariance Matrix
                   Estimator and a Direct Test for Heteroskedasticity},
  volume =        {48},
  year =          {1980},
  issn =          {00129682, 14680262},
  url =           {http://www.jstor.org/stable/1912934},
}

@article{Renyi1959,
  author =        {Renyi, Erdos},
  journal =       {Publicationes Mathematicate},
  pages =         {290--297},
  title =         {On random graph},
  volume =        {6},
  year =          {1959},
}

@manual{R,
  address =       {Vienna, Austria},
  author =        {{R Core Team}},
  organization =  {R Foundation for Statistical Computing},
  title =         {R: A Language and Environment for Statistical
                   Computing},
  year =          {2025},
  url =           {https://www.R-project.org/},
}

@article{Pastore2019,
  author =        {Pastore, Massimiliano and Calcagnì, Antonio},
  journal =       {Frontiers in Psychology},
  title =         {Measuring Distribution Similarities Between Samples:
                   A Distribution-Free Overlapping Index},
  volume =        {10},
  year =          {2019},
  doi =           {10.3389/fpsyg.2019.01089},
  issn =          {1664-1078},
  url =           {https://www.frontiersin.org/journals/psychology/articles/
                  10.3389/fpsyg.2019.01089},
}

@article{Sekulovski2024,
  author =        {Sekulovski, Nikola and Keetelaar, Sara and
                   Huth, Karoline and Wagenmakers, Eric-Jan and
                   van Bork, Riet and van den Bergh, Don and
                   Marsman, Maarten},
  journal =       {Multivariate Behavioral Research},
  month =         may,
  number =        {5},
  pages =         {913–933},
  publisher =     {Informa UK Limited},
  title =         {Testing Conditional Independence in Psychometric
                   Networks: An Analysis of Three {B}ayesian Methods},
  volume =        {59},
  year =          {2024},
  doi =           {10.1080/00273171.2024.2345915},
  issn =          {1532-7906},
  url =           {http://dx.doi.org/10.1080/00273171.2024.2345915},
}

@article{KauermannCarroll2001,
  title = {A Note on the Efficiency of Sandwich Covariance Matrix Estimation},
  volume = {96},
  ISSN = {1537-274X},
  url = {http://dx.doi.org/10.1198/016214501753382309},
  DOI = {10.1198/016214501753382309},
  number = {456},
  journal = {Journal of the American Statistical Association},
  publisher = {Informa UK Limited},
  author = {Kauermann,  G\"{o}ran and Carroll,  Raymond J},
  year = {2001},
  month = Dec,
  pages = {1387–1396}
}

@article{GeorgeMcCulloch1993,
  author = {George, Edward I. and McCulloch, Robert E.},
  title = {Variable Selection via {G}ibbs Sampling},
  journal = {Journal of the American Statistical Association},
  volume = {88}, number = {423}, pages = {881--889}, year = {1993},
  doi = {10.1080/01621459.1993.10476353}
}

@article{vanBorkulo2014,
  author = {van Borkulo, Claudia D. and Borsboom, Denny and Epskamp, Sacha and Blanken, Tessa F. and Boschloo, Lynn and Schoevers, Robert A. and Waldorp, Lourens J.},
  title = {A New Method for Constructing Networks from Binary Data},
  journal = {Scientific Reports},
  volume = {4}, pages = {5918}, year = {2014},
  doi = {10.1038/srep05918}
}

@article{KassRaftery1995,
  author = {Kass, Robert E. and Raftery, Adrian E.},
  title = {{B}ayes Factors},
  journal = {Journal of the American Statistical Association},
  volume = {90}, number = {430}, pages = {773--795}, year = {1995},
  doi = {10.2307/2291091}
}

@article{Huth2023,
  author = {Huth, Karoline and de Ron, Jill and Goudriaan, Anna E. and Luigjes, Judy and Mohammadi, Reza and van Holst, Ruth J. and others},
  title = {{B}ayesian Analysis of Cross-Sectional Networks: A Tutorial in {R} and {JASP}},
  journal = {Advances in Methods and Practices in Psychological Science},
  volume = {6}, number = {4}, pages = {1--18}, year = {2023},
  doi = {10.1177/25152459231193334}
}

@article{Brooks2003,
  author = {Brooks, Stephen P. and Giudici, Paolo and Roberts, Gareth O.},
  title = {Efficient Construction of Reversible Jump {M}arkov Chain {M}onte {C}arlo Proposal Distributions},
  journal = {Journal of the Royal Statistical Society Series B (Statistical Methodology)},
  volume = {65}, number = {1}, pages = {3--39}, year = {2003},
  doi = {10.1111/1467-9868.03711}
}

@Manual{R-dmrfit,
  title  = {dmrfit: Scalable {B}ayesian Inference for Discrete {M}arkov Random Fields},
  author = {Giuseppe Arena},
  year   = {2026},
  note   = {R package version 0.2.0},
  url    = {https://CRAN.R-project.org/package=dmrfit}
}

@InProceedings{StoehrFriel2015,
  title     = {Calibration of Conditional Composite Likelihood for {B}ayesian Inference on {G}ibbs Random Fields},
  author    = {Stoehr, Julien and Friel, Nial},
  booktitle = {Proceedings of the Eighteenth International Conference on Artificial Intelligence and Statistics},
  editor    = {Lebanon, Guy and Vishwanathan, S. V. N.},
  series    = {Proceedings of Machine Learning Research},
  volume    = {38},
  pages     = {921--929},
  publisher = {PMLR},
  year      = {2015},
  url       = {https://proceedings.mlr.press/v38/stoehr15.html}
}

@article{Varin2011,
  author  = {Varin, Cristiano and Reid, Nancy and Firth, David},
  title   = {An overview of composite likelihood methods},
  journal = {Statistica Sinica},
  volume  = {21},
  number  = {1},
  pages   = {5--42},
  year    = {2011}
}

@article{CattelanSartori2016,
  author  = {Cattelan, Manuela and Sartori, Nicola},
  title   = {Empirical and simulated adjustments of composite likelihood ratio statistics},
  journal = {Journal of Statistical Computation and Simulation},
  volume  = {86},
  number  = {5},
  pages   = {1056--1067},
  year    = {2016}
}

@article{Everaert2019,
author = {Jonas Everaert and Jutta Joormann},
title ={Emotion Regulation Difficulties Related to Depression and Anxiety: A Network Approach to Model Relations Among Symptoms, Positive Reappraisal, and Repetitive Negative Thinking},
journal = {Clinical Psychological Science},
volume = {7},
number = {6},
pages = {1304--1318},
year = {2019},
doi = {10.1177/2167702619859342},
URL = {https://doi.org/10.1177/2167702619859342},
eprint = {https://doi.org/10.1177/2167702619859342}
}

@book{Beck1996,
  author    = {Beck, Aaron T. and Steer, Robert A. and Brown, Gregory K.},
  title     = {Manual for the {Beck Depression Inventory-II}},
  publisher = {Psychological Corporation},
  address   = {San Antonio, TX},
  year      = {1996}
}

@article{vanderMaas2006,
  author = {{van der Maas}, Han L. J. and Dolan, Conor V. and Grasman, Raoul P. P. P. and Wicherts, Jelte M. and Huizenga, Hilde M. and Raijmakers, Maartje E. J.},
  title = {A Dynamical Model of General Intelligence: The Positive Manifold of Intelligence by Mutualism},
  journal = {Psychological Review},
  volume = {113}, number = {4}, pages = {842--861}, year = {2006}
}

@article{Cramer2012,
  author = {Cramer, Angélique O. J. and van der Sluis, Sophie and Noordhof, Arjen and Wichers, Marieke and Geschwind, Nicole and Aggen, Steven H. and Kendler, Kenneth S. and Borsboom, Denny},
  title = {Dimensions of Normal Personality as Networks in Search of Equilibrium: You Can't Like Parties if You Don't Like People},
  journal = {European Journal of Personality},
  volume = {26}, number = {4}, pages = {414--431}, year = {2012},
  doi = {10.1002/per.1866}
}

@article{Dalege2016,
  author = {Dalege, Jonas and Borsboom, Denny and van Harreveld, Frenk and van den Berg, Helma and Conner, Mark and {van der Maas}, Han L. J.},
  title = {Toward a Formalized Account of Attitudes: The Causal Attitude Network ({CAN}) Model},
  journal = {Psychological Review},
  volume = {123}, number = {1}, pages = {2--22}, year = {2016},
  doi = {10.1037/a0039802}
}

@article{MengWong_1996,
  author  = {Meng, Xiao-Li and Wong, Wing Hung},
  title   = {Simulating ratios of normalizing constants via a simple identity: a theoretical exploration},
  journal = {Statistica Sinica},
  volume  = {6},
  pages   = {831--860},
  year    = {1996}
}

@misc{vandenBerghEtAl_2026,
  author        = {van den Bergh, Don and Clyde, Merlise A. and Raftery, Adrian E. and Marsman, Maarten},
  title         = {Reversible Jump {MCMC} With No Regrets: {B}ayesian Variable Selection Using Mixtures of Mutually Singular Distributions},
  year          = {2026},
  eprint        = {2604.27791},
  archivePrefix = {arXiv},
  primaryClass  = {stat.ME},
  url           = {https://arxiv.org/abs/2604.27791}
}

@article{GelmanEtAl1996,
 ISSN = {10170405, 19968507},
 URL = {http://www.jstor.org/stable/24306036},
 author = {Andrew Gelman and Xiao-Li Meng and Hal Stern},
 journal = {Statistica Sinica},
 number = {4},
 pages = {733--760},
 publisher = {Institute of Statistical Science, Academia Sinica},
 title   = {Posterior predictive assessment of model fitness via realized discrepancies},
 urldate = {2026-12-22},
 volume = {6},
 year = {1996}
}

\clearpage
\appendix
\section{Log Acceptance Ratios}
\label{app:acceptance}

Here we give the log acceptance ratios of the moves of one iteration, in the order in which they are performed, for a sampler with state $\bm{\psi}$ and log-likelihood $\ell(\bm{\psi})$: $\bm{\psi} = \etab$ and $\ell = \log f$ for \EXM, $\log\PL$ for \PLM, and $\bm{\psi} = \betab$ and $\ell(\betab) = \log\PL(\X;\etab(\betab))$ for \COREM. $\bm{\psi}^{(k=0)}$ is $\bm{\psi}$ with $\psi_k = 0$, $\bm{\psi}'$ is $\bm{\psi}$ with $\psi_k$ replaced by the proposed $\psi_k'$, and $q_k$ is the Newton proposal~\eqref{eq:newton-proposal}.

\begin{center}
\small
\begin{tabular}{@{}>{\raggedright\arraybackslash}p{3.2cm}l@{}}
\toprule
Move & Log acceptance ratio \\
\midrule
within, edge $k$ present &
$\begin{aligned}[t]
 &\ell(\bm{\psi}') - \ell(\bm{\psi}) + \log\fslab(\psi_k') - \log\fslab(\psi_k)
  + \log q(\psi_k \mid \psi_k') - \log q(\psi_k' \mid \psi_k)
\end{aligned}$ \\[0.6ex]
add edge $k$, $\psi_k' \sim q_k$ &
$\begin{aligned}[t]
 &\ell(\bm{\psi}') - \ell(\bm{\psi}^{(k=0)}) + \log\fslab(\psi_k') - \log q_k(\psi_k')
  + \log\tfrac{a + s}{b + K - 1 - s}
\end{aligned}$ \\[0.6ex]
delete edge $k$ &
$\begin{aligned}[t]
 &\ell(\bm{\psi}^{(k=0)}) - \ell(\bm{\psi}) - \log\fslab(\psi_k) + \log q_k(\psi_k)
  + \log\tfrac{b + K - s}{a + s - 1}
\end{aligned}$ \\[0.6ex]
block, $\bm{x} = (\bm{\psi}_\mu, \bm{\psi}_{\mathcal{A}})$ &
$\begin{aligned}[t]
 &\ell(\bm{\psi}') - \ell(\bm{\psi}) + \textstyle\sum_l \big[\log p(\psi_{\mu,l}') - \log p(\psi_{\mu,l})\big]
  + \textstyle\sum_{k\in\mathcal{A}} \big[\log\fslab(\psi_k') - \log\fslab(\psi_k)\big] \\
 &+ \log q(\bm{x} \mid \bm{x}') - \log q(\bm{x}' \mid \bm{x})
\end{aligned}$ \\
\bottomrule
\end{tabular}
\end{center}
In the log acceptance ratios for adding or deleting an edge, $s$ is the number of present edges before the move, $K$ the number of possible edges, and the prior odds are those of the beta-Bernoulli prior~\eqref{eq:beta-bernoulli}. In the block move, $\mathcal{A} = \{k : \gamma_k = 1\}$ is the set of present edges, $\bm{\psi}_\mu$ and $\bm{\psi}_{\mathcal{A}}$ are the coordinates of $\bm{\psi}$ for the thresholds and for the present edges, and $p(\psi_{\mu,l})$ is the prior density of a threshold coordinate. With $\bm{d} = \bm{x}' - \bm{x}$, $\bm{g} = \nabla\log\pi(\bm{x})$ and $\bm{g}' = \nabla\log\pi(\bm{x}')$, the log proposal ratio of the block move is
\[
  \log q(\bm{x}\mid\bm{x}') - \log q(\bm{x}'\mid\bm{x}) = -\tfrac{1}{2}\,\bm{d}^\top(\bm{g} + \bm{g}') - \tfrac{\sigma^2}{8}\big(\bm{g}'^\top\mathbf{S}_{\mathcal{A}}\bm{g}' - \bm{g}^\top\mathbf{S}_{\mathcal{A}}\bm{g}\big),
\]
which needs only products with $\mathbf{S}_{\mathcal{A}}$ \citep[Proposition~1]{Titsias2024}. For \DMHM, $\ell(\bm{\psi}') - \ell(\bm{\psi})$ is replaced by its Monte Carlo estimate (Appendix~\ref{app:dmh}).

\paragraph{Inclusion probabilities.} Let $\gamma_k^{\mathrm{before}}$ be the indicator of edge $k$ before its add/delete move and $\alpha$ the acceptance probability of the proposed flip. The indicator after the move, $\gamma_k^{\mathrm{after}}$, equals $1 - \gamma_k^{\mathrm{before}}$ with probability $\alpha$ and $\gamma_k^{\mathrm{before}}$ otherwise. Conditional on everything but the accept/reject draw, its expected value is
\[
  (1 - \gamma_k^{\mathrm{before}})\,\alpha + \gamma_k^{\mathrm{before}}\,(1 - \alpha) = \gamma_k^{\mathrm{before}} + (1 - 2\gamma_k^{\mathrm{before}})\,\alpha,
\]
which is $\alpha$ for an absent edge and $1 - \alpha$ for a present one. Under stationarity the state after the move is distributed as the target, so by the law of iterated expectations the expected value of this term is $\mathrm{PIP}_k$. Its average over the kept iterations is therefore a consistent estimator of the PIP.

\section{Proofs}
\label{app:proofs}

\begin{proof}[Proof of Proposition~\ref{prop:validity}]
As in CoRe for estimation \citep{Arena2026}, only the pseudo-likelihood is evaluated at $\etab(\betab)$ and the prior is placed on $\betab$. The target is therefore defined directly on $\betab$, and no change of variables is involved. Its density $\pi(\betab, \gammab \mid \X)$ is taken with respect to the measure that puts a point mass at zero on $\beta_k$ if $\gamma_k = 0$, and Lebesgue measure on $\beta_k$ if $\gamma_k = 1$ and on the threshold coordinates $\beta_{\mu,l}$ \citep{Gottardo2008}. A move from $(\betab, \gammab)$ proposes $(\betab', \gammab')$ with density $q(\betab', \gammab' \mid \betab, \gammab)$ and accepts it with probability
\[
  \alpha = \min\left\{1,\; \frac{\pi(\betab', \gammab' \mid \X)\,q(\betab, \gammab \mid \betab', \gammab')}{\pi(\betab, \gammab \mid \X)\,q(\betab', \gammab' \mid \betab, \gammab)}\right\}.
\]
Multiplying by the denominator of the ratio gives
\[
  \pi(\betab, \gammab \mid \X)\,q(\betab', \gammab' \mid \betab, \gammab)\,\alpha = \min\big\{\pi(\betab, \gammab \mid \X)\,q(\betab', \gammab' \mid \betab, \gammab),\; \pi(\betab', \gammab' \mid \X)\,q(\betab, \gammab \mid \betab', \gammab')\big\}.
\]
The right-hand side does not change when $(\betab, \gammab)$ and $(\betab', \gammab')$ are exchanged. It therefore also equals $\pi(\betab', \gammab' \mid \X)\,q(\betab, \gammab \mid \betab', \gammab')\,\alpha'$, with $\alpha'$ the acceptance probability of the reverse move, which is detailed balance. It remains to identify the proposal and its reverse for each move of Algorithm~\ref{alg:iteration}.

\textit{Within and block moves.} These moves keep the indicators fixed, $\gammab' = \gammab$, and the reverse move is the same MALA or FisherMALA proposal started at $\betab'$. The preconditioner $\mathbf{S}_{\mathcal{A}}$ depends on the state only through $\gammab$, so it is the same in both directions. If $\gamma_k = 0$, the within move of edge $k$ leaves the state unchanged.

\textit{Add/delete move.} Let $\gamma_k = 0$, so that $\beta_k = 0$, and let $(\betab', \gammab')$ differ from $(\betab, \gammab)$ only in edge $k$, with $\gamma_k' = 1$. The add move draws $\beta_k'$ from $q_k$, and the delete move is deterministic, so that its proposal density is one. The proposal $q_k$ is built at $\beta_k = 0$ from the other coordinates, which the two states share, so it is the density that the reverse add would use. Hence
\[
  \pi(\betab, \gammab \mid \X)\,q_k(\beta_k')\,\alpha = \min\big\{\pi(\betab, \gammab \mid \X)\,q_k(\beta_k'),\; \pi(\betab', \gammab' \mid \X)\big\} = \pi(\betab', \gammab' \mid \X)\,\alpha',
\]
where $\alpha$ belongs to the add and $\alpha'$ to the delete. Each move therefore leaves the target invariant, and so does their composition, since the order of the edges is drawn independently of the state.
\end{proof}

\begin{proof}[Proof of Proposition~\ref{prop:spike}]
\textit{(i)} When both the prior and the pseudo-likelihood are evaluated at $\etab(\betab)$, the target on $(\betab, \gammab)$ is the \PLM\ posterior of $(\etab, \gammab)$ written in the coordinates $\betab = \betab(\etab)$. The map leaves $\gammab$ unchanged, so the marginal of the indicators is that of \PLM, $\tilde\pi(\gammab\mid\X) \propto p(\gammab)\int\PL(\X;\etab)\,\pi_{\etab}(\etab\mid\gammab)\,d\etab_{\gammab}$, for every $\A$. If $\gamma_k = 0$, then $\eta_k = 0$ and $\betab$ lies on the image of $\{\eta_k = 0\}$, the hyperplane $\{\betab : [\A^{-1}(\betab - \etab^\star) + \etab^\star]_k = 0\}$. On it,
\[
  \beta_k = (1 - [\A]_{kk})\,\eta^\star_k + \sum_{j \neq k} [\A]_{kj}\,(\eta_j - \eta^\star_j),
\]
which is not zero in general, because the map is centered at $\etab^\star$ and $\A$ is dense. This is a statement about the target: a sampler for it has to delete edge $k$ by setting $\eta_k = 0$, not $\beta_k = 0$ as Algorithm~\ref{alg:iteration} does.

\textit{(ii)} With the prior on $\betab$, the target~\eqref{eq:core-target} is a MoMS target in $\betab$ with $\ell(\betab) = \log\PL(\X;\etab(\betab))$, and integrating out $\betab_{\gammab}$, the thresholds and the coordinates of the present edges, gives the posterior of the indicators, \[   \pi(\gammab \mid \X) \propto p(\gammab)\int \PL\big(\X;\etab(\betab)\big)\,\pi_{\betab}(\betab \mid \gammab)\,d\betab_{\gammab}. \] Its integrand evaluates the pseudo-likelihood at $\etab(\betab)$, which depends on $\A$. Mapped back to $\etab$ by the same bijection, this target is the \PLM\ posterior under the prior obtained by carrying $\pi_{\betab}$ through $\betab(\etab)$, whose spikes lie on the hyperplanes $\{\etab : \beta_k(\etab) = 0\}$. This prior differs from $\pi_{\etab}$ and changes with $\A$, and so does the posterior of the indicators. For $\A = \mathbf{I}$, $\betab = \etab$ and, with $\pi_{\betab} = \pi_{\etab}$, the target is that of \PLM.
\end{proof}

\section{Rescaling Ingredients}
\label{app:ingredients}

The ingredients of \COREM\ are computed once, from the data, before sampling (Algorithm~\ref{alg:ingredients}). The target covariance is likelihood-only: the prior enters the target on $\betab$ (Section~\ref{subsec:rescaling-matrix}).

\begin{algorithm}[ht]
\caption{Rescaling ingredients of \COREM}
\label{alg:ingredients}
\begin{algorithmic}[1]
\Require data $\X$ ($n$ observations), number of simulated patterns $L$
\State $\hat{\etab}_{\mathrm{MAP}} \gets \arg\max_{\etab}\,\{\log\PL(\X;\etab) + \log\pi(\etab)\}$, the pseudo-posterior mode of the full model, also the starting value of the samplers
\State $\etab^\star \gets \arg\max_{\etab}\,\log\PL(\X;\etab)$, the maximum pseudo-likelihood estimate of the full model, computed from $\hat{\etab}_{\mathrm{MAP}}$ (if it does not exist, e.g.\ with sparse categories, the anchor is $\hat{\etab}_{\mathrm{MAP}}$)
\State $-\Hm \gets -\nabla^2\log\PL(\X;\etab^\star)$ \Comment{analytic, likelihood only}
\State draw $L$ starting rows from $\X$ with replacement, and run $5$ Gibbs iterations from each under the OMRF at $\hat{\etab}_{\mathrm{MAP}}$: patterns $\mathbf{y}_1, \dots, \mathbf{y}_L$
\State $\mathbf{g}_l \gets \nabla\log\PL(\mathbf{y}_l;\hat{\etab}_{\mathrm{MAP}})$, \quad $\bar{\mathbf{g}} \gets L^{-1}\sum_l\mathbf{g}_l$
\State $\bar\Hm \gets (n/L)\sum_l\nabla^2\log\PL(\mathbf{y}_l;\hat{\etab}_{\mathrm{MAP}})$, \quad
       $\mathbf{J} \gets (n/L)\sum_l(\mathbf{g}_l - \bar{\mathbf{g}})(\mathbf{g}_l - \bar{\mathbf{g}})^\top$
\State $\V \gets (-\bar\Hm)^{-1}\,\mathbf{J}\,(-\bar\Hm)^{-1}$ 
\Comment{$\bm{\Sigma}_{\GHW}$}
\State $\V \gets (\V + \V^\top)/2$; \quad $\bm{\Gamma} \gets \mathrm{chol}(\V)$, $\mathbf{L} \gets \mathrm{chol}(-\Hm)$ \Comment{lower-triangular factors}
\State $\A \gets \bm{\Gamma}\mathbf{L}^\top$, \quad $\A^{-1} \gets \mathbf{L}^{-\top}\bm{\Gamma}^{-1}$
\State \Return $\etab^\star$, $\A^{-1}$ (the sampler uses only these two)
\end{algorithmic}
\end{algorithm}

Three details matter here. First, the score variance $\mathbf{J}$ is centered at the mean simulated score $\bar{\mathbf{g}}$. Under the OMRF at $\hat{\etab}_{\mathrm{MAP}}$, the expected pseudo-likelihood score at the same point is exactly zero, because each conditional score has conditional mean zero. The simulated patterns, however, come from a finite number of Gibbs iterations started at observed rows, so their mean score is not exactly zero, and centering removes this bias from $\mathbf{J}$. Second, $\bar\Hm$ and $\mathbf{J}$ are averages over $L$ patterns rescaled to the sample size $n$, so $\bm{\Sigma}_{\GHW}$ is the covariance of the estimator from $n$ observations. Its Monte Carlo error depends on $L$ and not on $n$, which is what makes it usable at small $n$. Third, the simulated patterns start from observed rows, which are close to draws from the model, so that a few Gibbs iterations suffice. The draws that start from the same row are correlated, which lowers the effective $L$ when $n$ is small.

The ingredients are computed once, before sampling, and their cost is small. With $L = 10^5$ patterns, they take about $5$ seconds at $p = 20$ and in the application ($p = 21$), less than $0.1\%$ of the run time of a chain of \COREM.

\section{The \DMHM\ Sampler}
\label{app:dmh}

\DMHM\ uses the full log-likelihood $\ell(\etab) = \etab^\top\mathbf{S}(\X) - n\log Z(\etab)$, with $\mathbf{S}(\X) = \sum_\nu\mathbf{s}(\X_\nu)$, and replaces $\log Z(\etab') - \log Z(\etab)$ with an estimate from $L$ auxiliary draws, $\mathbf{y}_1, \dots, \mathbf{y}_L$. The draws are made at a parameter $\etab_0$, each by $5$ Gibbs iterations from a randomly chosen observed row, as in \citet{Arena2026}. The draws give the weights $w_l(\etab) = \exp\{(\etab - \etab_0)^\top \mathbf{s}(\mathbf{y}_l)\}$. In the edge moves, the ratio of normalizing constants is estimated by
\[
  \widehat{\frac{Z(\etab')}{Z(\etab)}} = \frac{\sum_l w_l(\etab')}{\sum_l w_l(\etab)},
\]
the Monte Carlo Metropolis--Hastings estimator of \citet{LiangJin2013}, which averages the auxiliary ratio of DMH \citep{Liang_2010} over $L$ draws instead of multiplying it over one auxiliary data set of size $n$. Each edge pass starts from draws made at the current state, namely those of the block move of the previous iteration if it was accepted, because they were made at its proposal, and new draws otherwise. One set of draws then serves all edge moves of the pass, which makes edge selection affordable. After an accepted edge move, the weights are updated at cost $O(L)$, and new draws are made at the current state when their effective sample size falls below $L/2$. The block move uses the Monte Carlo gradient $\mathbf{S}(\X) - n\,\hat{\mathbb{E}}[\mathbf{s}]$ and makes new draws $\mathbf{y}'_1, \dots, \mathbf{y}'_L$ at the proposal $\etab'$, which become the current draws if the move is accepted.

\paragraph{Ratio in the block move.} The block move therefore has draws for both ends of the move, the current draws $\mathbf{y}_l$, made at $\etab_0$ and reweighted to $\etab$, and the new draws $\mathbf{y}'_l$, made at $\etab'$, and we use both to estimate the ratio of normalizing constants by bridge sampling \citep{MengWong_1996}. For two distributions with probabilities $q_1/c_1$ and $q_2/c_2$, with expectations $\mathbb{E}_1$ and $\mathbb{E}_2$, and a function $\alpha$,
\[
  \frac{c_1}{c_2} = \frac{\mathbb{E}_2[q_1 \alpha]}{\mathbb{E}_1[q_2 \alpha]},
\]
because both expectations equal the sum of $q_1 q_2 \alpha$ over all response patterns, divided by $c_2$ and by $c_1$. We take the geometric bridge $\alpha = (q_1 q_2)^{-1/2}$, with $q_1 = \exp\{\etab'^\top \mathbf{s}(\mathbf{y})\}$, $c_1 = Z(\etab')$, $q_2 = \exp\{\etab^\top \mathbf{s}(\mathbf{y})\}$ and $c_2 = Z(\etab)$. With $\bm{\delta} = \etab' - \etab$, replacing the expectations by averages over the draws gives
\[
  \widehat{\frac{Z(\etab')}{Z(\etab)}} =
  \frac{\sum_l w_l(\etab) \exp\{\bm{\delta}^\top \mathbf{s}(\mathbf{y}_l)/2\} \,/\, \sum_l w_l(\etab)}
       {L^{-1} \sum_l \exp\{-\bm{\delta}^\top \mathbf{s}(\mathbf{y}'_l)/2\}}.
\]
The numerator estimates the change from $\etab$ to the midpoint $(\etab + \etab')/2$, and the denominator the change from $\etab'$ to the same midpoint, so that each set of draws covers only half of the move.

\paragraph{Line evaluation.} Along the line $\theta_k = \theta_k^{\mathrm{start}} + t$ of an edge move, only the statistic $v_l = y_{li}y_{lj}$ of edge $k = (i, j)$ changes, and the weights become $w_l\exp(t\,v_l)$. The derivatives needed by the within and the add/delete moves are
\[
  \frac{d}{dt}\ell = S_k(\X) - n\,\hat{\mathbb{E}}_t[v], \qquad \frac{d^2}{dt^2}\ell = -n\,\widehat{\mathrm{Var}}_t[v],
\]
with $\hat{\mathbb{E}}_t$ and $\widehat{\mathrm{Var}}_t$ the weighted mean and variance over the draws. For four categories, $v_l = y_{li}y_{lj}$ takes only seven values, namely $\{0, 1, 2, 3, 4, 6, 9\}$. The sampler therefore sums the weights by value once per edge, and each evaluation along the line is then a sum of at most seven terms instead of $L$.

\paragraph{Choice of $L$.} The auxiliary draws introduce an error into the log acceptance ratio, through the estimate of $\log Z(\etab') - \log Z(\etab)$. For one edge move, and treating the draws as independent, three considerations give the size of this error. First, the error of the estimate shrinks as $1/\sqrt{L}$. Second, the log-likelihood contains $\log Z$ once for each observation, so the error of the log acceptance ratio is $n$ times that of the estimate. Third, the posterior concentrates as $n$ grows, so the moves become smaller, of order $1/\sqrt{n}$, and the ratio of a smaller move is estimated with a smaller error. Together, the error of the log acceptance ratio is of order $n \times (1/\sqrt{n}) \times (1/\sqrt{L}) = \sqrt{n/L}$. We therefore set $L = c\,n$, which keeps the error about the same for every sample size, and use $c = 50$ in the simulation study and $c = 100$ in the application.

This argument concerns one edge move with independent draws. The error of the block move, which changes all present parameters at once, the reweighting of the draws within an edge pass and the correlation of the Gibbs draws also depend on $p$, the density and $r$. We therefore check $c = 50$ numerically: against \EXM\ at $p = 10$ ($c \in \{10, 20, 50, 100\}$, two chains each, $5$ data sets at each density $0.05$, $0.5$ and $0.95$ and $r \in \{2, 8\}$), and $c = 50$ against $c = 100$ at $p = 20$ ($25$ data sets at each density $0.05$, $0.5$ and $0.95$ and $r \in \{2, 8\}$, two chains each), with $c = 10$ and $c = 20$ also at $r = 2$. At $p = 10$, the PIPs of \DMHM\ with $c = 50$ differ from those of \EXM\ by $0.006$ on average, which is within the Monte Carlo error of the chains. The posterior standard deviations of the interactions are also almost the same (ratio $1.01$), and the overlapping index with \EXM\ is $0.98$, the same as between two chains of \EXM. The bias of the log inclusion odds is $0.07$ at $c = 10$, $0.03$ at $c = 20$ and $-0.01$ at $c = 50$ and $c = 100$. At $p = 20$, the PIPs with $c = 50$ and $c = 100$ differ by $0.008$ on average, again within the Monte Carlo error, the posterior standard deviations agree (ratio $1.00$), and the overlapping index between the two is $0.98$, as between two chains with $c = 100$. With $c = 10$ at $r = 2$, in contrast, the PIPs of the uncertain interactions are higher by $0.01$ on average, so the check detects the effect of too few auxiliary draws. 

\section{Additional Simulation Results}
\label{app:simulation-results}

Numbers are summarized, and figures are drawn, as in Section~\ref{subsec:simulation-results}. Metrics that are not in Section~\ref{subsec:metrics} are defined where they are used, with the same notation.

\begin{figure}[tp]
\centering
\def\svgwidth{0.9\textwidth}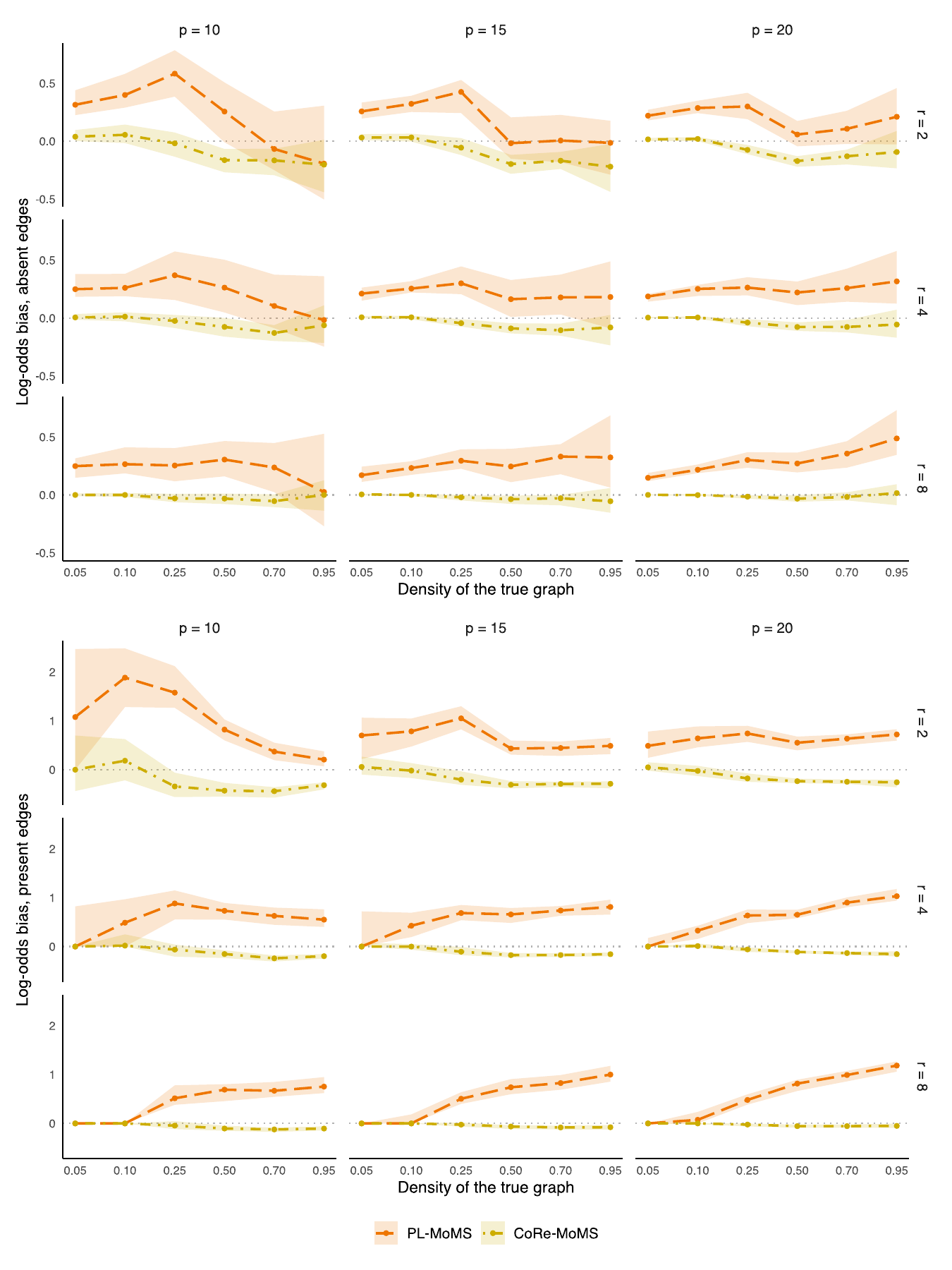
\caption{Bias of the log inclusion odds against \DMHM. \textit{Top}: absent edges. \textit{Bottom}: present edges. \textit{Lines}: median over the data sets, by density of the true graph. \textit{Bands}: first to third quartile. \textit{Columns}: number of variables $p$. \textit{Rows}: observations per parameter $r$. \textit{Dotted horizontal line}: no bias.}
\label{fig:logodds}
\end{figure}

\begin{figure}[tp]
\centering
\def\svgwidth{0.9\textwidth}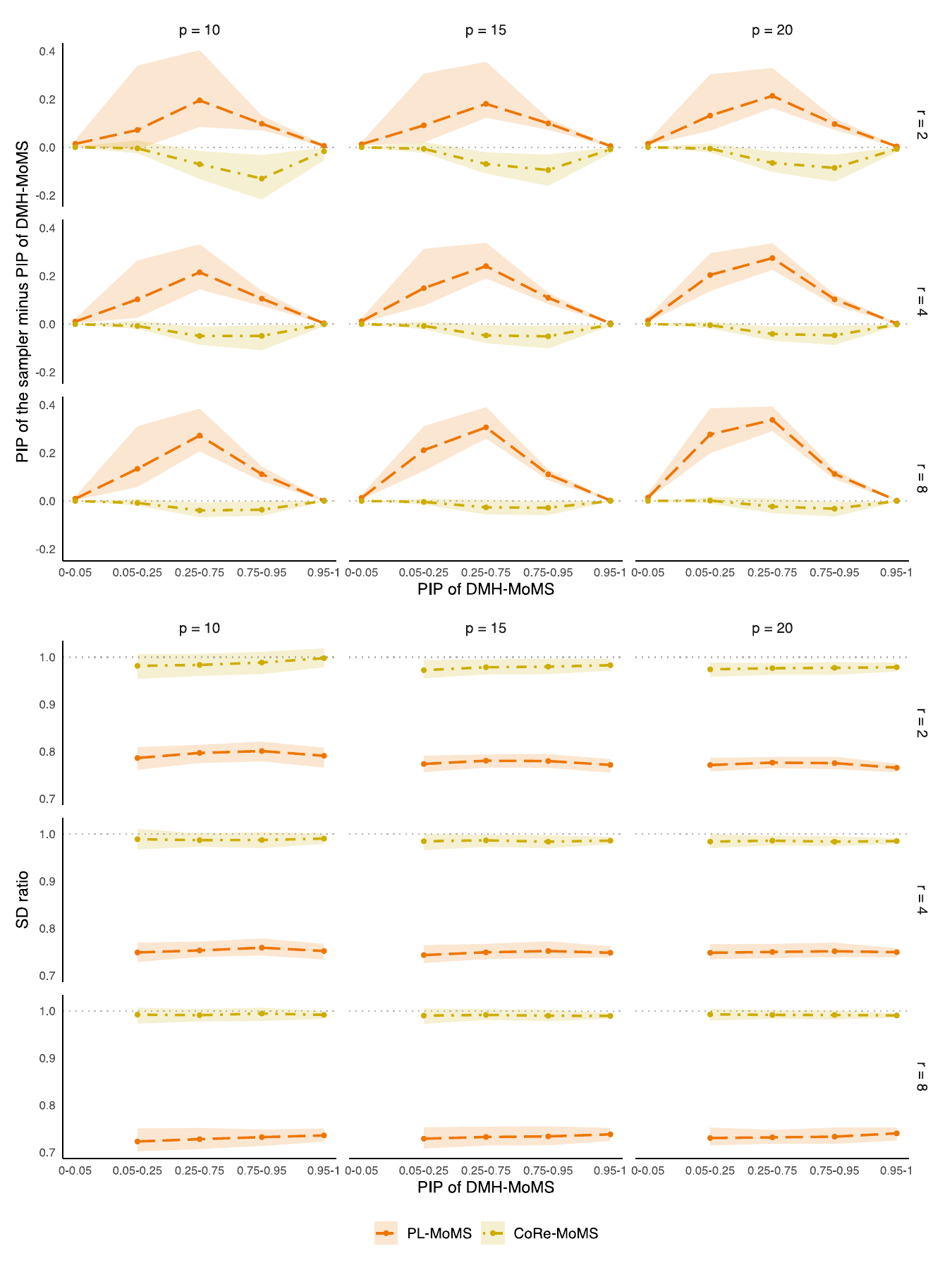
\caption{\textit{Top}: PIP of the sampler minus the PIP of \DMHM, by the PIP of \DMHM. \textit{Bottom}: ratio of the posterior standard deviations of the interactions given inclusion, by the PIP of \DMHM. \textit{Lines}: median over the data sets of the average over the edges of a class. \textit{Bands}: first to third quartile. \textit{Columns}: number of variables $p$. \textit{Rows}: observations per parameter $r$. \textit{Dotted horizontal line}: no difference from \DMHM.}
\label{fig:edge-pip}
\end{figure}

\begin{figure}[tp]
\centering
\def\svgwidth{0.9\textwidth}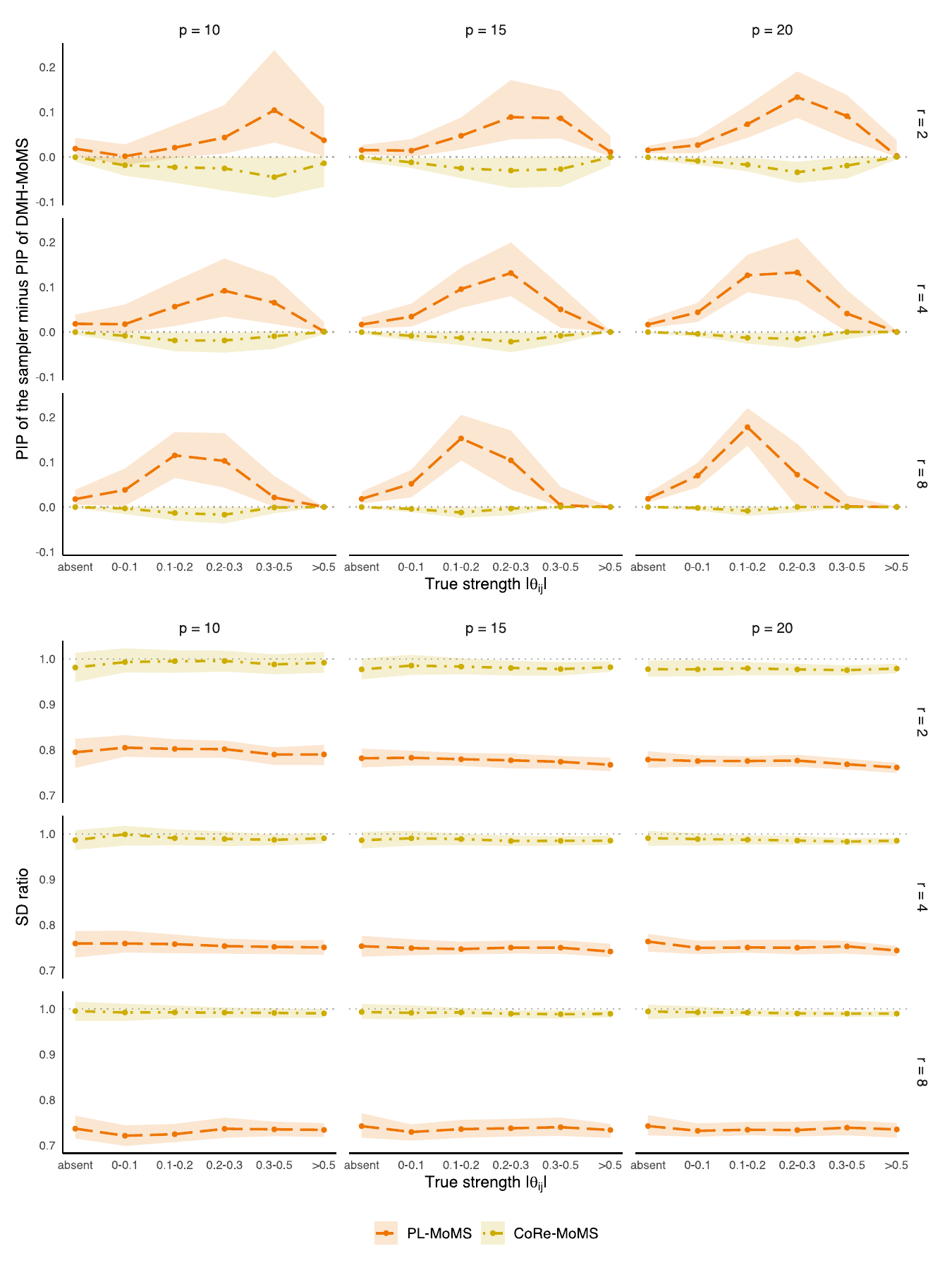
\caption{\textit{Top}: PIP of the sampler minus the PIP of \DMHM, by the true strength $|\theta_{ij}|$ of the edge. \textit{Bottom}: ratio of the posterior standard deviations of the interactions given inclusion, by the same classes. \textit{Lines}: median over the data sets of the average over the edges of a class. \textit{Bands}: first to third quartile. \textit{Columns}: number of variables $p$. \textit{Rows}: observations per parameter $r$. \textit{Dotted horizontal line}: no difference from \DMHM.}
\label{fig:edge-strength}
\end{figure}

\paragraph{Evidence for edges.} Figure~\ref{fig:logodds} gives the bias of the log inclusion odds by density. The bias of \PLM\ is positive on present edges, or zero in the sparsest graphs, and it is positive on absent edges except in some dense graphs at $r = 2$ and $r = 4$. The bias of \COREM\ is negative at $r = 2$ in the denser graphs, down to about $-0.4$ on present edges and $-0.2$ on absent edges, and it shrinks as $r$ grows. Figure~\ref{fig:edge-pip} compares the PIPs by the PIP of the reference. The PIPs of \PLM\ exceed those of the reference most for reference values between $0.25$ and $0.75$. The PIPs of \COREM\ are slightly below the reference between $0.25$ and $0.95$, by at most about $0.13$ at $r = 2$ and by less than $0.05$ at $r = 8$. Figure~\ref{fig:edge-strength} gives the same comparison by the true strength $|\theta_{ij}|$ and shows that the excess of \PLM\ is largest for edges with $0.1 < |\theta_{ij}| < 0.5$, that it moves towards weaker edges as $r$ grows, and that it is small for strong edges. In Figures~\ref{fig:edge-pip} and~\ref{fig:edge-strength}, the SD ratios in the bottom panels are nearly constant across the classes, so \PLM\ underestimates the posterior standard deviations of weak and strong edges alike.

\paragraph{Continuous part and thresholds.} The mean absolute standardized difference (MASD) measures how far the posterior means given inclusion are from those of the reference,
\[
  \mathrm{MASD} = \frac{1}{|\mathcal{K}|}\sum_{k \in \mathcal{K}} \frac{|\bar\theta_k - \bar\theta_k^{\mathrm{ref}}|}{s_k^{\mathrm{ref}}},
\]
where $\bar\theta_k$ and $\bar\theta_k^{\mathrm{ref}}$ are the posterior means of $\theta_k$ given inclusion under the sampler and under the reference. For the thresholds, which are present in every graph, we take the median SD ratio and the MASD over all of them. Table~\ref{tab:continuous} gives both metrics for the interactions and the thresholds. For the interactions, \COREM\ has the smaller MASD in every $(p, r)$ group, and it decreases faster with $r$ than that of \PLM\ (from $0.25$ to $0.13$ at $p = 10$, against $0.35$ to $0.29$). The SD ratio of the thresholds is $0.89$ to $0.91$ for \PLM\ and $0.98$ to $0.99$ for \COREM. The MASD of the thresholds is instead larger for \COREM\ than for \PLM\ at $r = 2$ and $r = 4$ ($0.47$ against $0.30$ at $p = 10$ and $r = 2$), and close to it at $r = 8$. For \COREM, it also increases with $p$ (from $0.47$ to $0.59$ at $r = 2$).

\begin{table}[t]
\centering
\footnotesize
\setlength{\tabcolsep}{3pt}
\caption{Continuous part of the posterior against DMH-MoMS: SD ratio and mean absolute standardized difference (MASD) of the interactions and of the thresholds (thr.). Median over the data sets of each $(p, r)$ group, pooled over the six densities, with the first and third quartile in parentheses.}
\label{tab:continuous}
\begin{tabular}{rrlcccc}
\toprule
$p$ & $r$ & Method & SD ratio & MASD & SD ratio, thr. & MASD, thr. \\
\midrule
10 & 2 & PL-MoMS & 0.79 (0.76, 0.80) & 0.35 (0.30, 0.41) & 0.89 (0.86, 0.99) & 0.30 (0.23, 0.41) \\
 &  & CoRe-MoMS & 0.99 (0.97, 1.00) & 0.25 (0.20, 0.31) & 0.99 (0.97, 1.00) & 0.47 (0.31, 0.60) \\
\cmidrule(lr){2-7}
 & 4 & PL-MoMS & 0.75 (0.73, 0.76) & 0.33 (0.25, 0.38) & 0.90 (0.87, 0.98) & 0.24 (0.18, 0.31) \\
 &  & CoRe-MoMS & 0.99 (0.98, 1.00) & 0.17 (0.14, 0.21) & 0.99 (0.98, 1.00) & 0.31 (0.20, 0.44) \\
\cmidrule(lr){2-7}
 & 8 & PL-MoMS & 0.73 (0.72, 0.75) & 0.29 (0.21, 0.36) & 0.91 (0.88, 0.98) & 0.22 (0.16, 0.28) \\
 &  & CoRe-MoMS & 0.99 (0.98, 1.00) & 0.13 (0.11, 0.16) & 0.99 (0.98, 1.00) & 0.22 (0.14, 0.32) \\
\midrule
15 & 2 & PL-MoMS & 0.77 (0.76, 0.78) & 0.36 (0.28, 0.40) & 0.89 (0.87, 0.97) & 0.29 (0.25, 0.35) \\
 &  & CoRe-MoMS & 0.98 (0.97, 0.99) & 0.24 (0.21, 0.29) & 0.98 (0.97, 0.99) & 0.53 (0.32, 0.70) \\
\cmidrule(lr){2-7}
 & 4 & PL-MoMS & 0.75 (0.73, 0.76) & 0.35 (0.24, 0.41) & 0.89 (0.88, 0.96) & 0.26 (0.21, 0.31) \\
 &  & CoRe-MoMS & 0.99 (0.98, 0.99) & 0.19 (0.16, 0.22) & 0.99 (0.98, 0.99) & 0.40 (0.22, 0.53) \\
\cmidrule(lr){2-7}
 & 8 & PL-MoMS & 0.74 (0.72, 0.75) & 0.32 (0.23, 0.38) & 0.90 (0.89, 0.96) & 0.24 (0.20, 0.28) \\
 &  & CoRe-MoMS & 0.99 (0.98, 1.00) & 0.14 (0.12, 0.17) & 0.99 (0.99, 1.00) & 0.26 (0.15, 0.39) \\
\midrule
20 & 2 & PL-MoMS & 0.77 (0.76, 0.78) & 0.38 (0.29, 0.43) & 0.90 (0.88, 0.94) & 0.30 (0.26, 0.34) \\
 &  & CoRe-MoMS & 0.98 (0.97, 0.99) & 0.25 (0.22, 0.29) & 0.98 (0.97, 0.99) & 0.59 (0.34, 0.77) \\
\cmidrule(lr){2-7}
 & 4 & PL-MoMS & 0.75 (0.74, 0.76) & 0.36 (0.25, 0.42) & 0.90 (0.89, 0.95) & 0.27 (0.23, 0.31) \\
 &  & CoRe-MoMS & 0.98 (0.98, 0.99) & 0.19 (0.16, 0.22) & 0.99 (0.98, 0.99) & 0.42 (0.23, 0.57) \\
\cmidrule(lr){2-7}
 & 8 & PL-MoMS & 0.74 (0.73, 0.75) & 0.33 (0.24, 0.39) & 0.91 (0.89, 0.94) & 0.26 (0.21, 0.30) \\
 &  & CoRe-MoMS & 0.99 (0.98, 0.99) & 0.15 (0.12, 0.17) & 0.99 (0.99, 1.00) & 0.29 (0.16, 0.40) \\
\bottomrule
\end{tabular}
\end{table}

\paragraph{Graph recovery.} Table~\ref{tab:recovery} gives the sensitivity and specificity against the truth. For $r = 2$, $4$ and $8$, the median sensitivity of \DMHM\ is $0.45$, $0.59$ and $0.73$ at $p = 10$, and $0.43$, $0.59$ and $0.69$ at $p = 15$. At $p = 20$, it is $0.41$, $0.55$ and $0.64$. The sensitivity of \PLM\ is higher ($0.52$, $0.68$ and $0.82$ at $p = 10$), whereas that of \COREM\ is the same as that of the reference at $r = 8$ and lower by at most $0.06$ at $r = 2$ and $4$. The median specificity is $1.00$ for \DMHM\ and \COREM. For \PLM, it is $1.00$ at $p = 10$ and $0.98$ to $0.99$ at $p = 15$ and $20$, with a first quartile of $0.95$ to $0.96$.

\begin{table}[t]
\centering
\footnotesize
\setlength{\tabcolsep}{3pt}
\caption{Graph recovery of the median probability graph against the true graph: sensitivity (SEN) and specificity (SPE), with the values of DMH-MoMS (ref.) in the last row of each group. Median over the data sets of each $(p, r)$ group, pooled over the six densities, with the first and third quartile in parentheses.}
\label{tab:recovery}
\begin{tabular}{rrlcc}
\toprule
$p$ & $r$ & Method & SEN & SPE \\
\midrule
10 & 2 & PL-MoMS & 0.52 (0.41, 0.82) & 1.00 (0.95, 1.00) \\
 &  & CoRe-MoMS & 0.39 (0.29, 0.55) & 1.00 (1.00, 1.00) \\
 &  & DMH-MoMS (ref.) & 0.45 (0.33, 0.55) & 1.00 (1.00, 1.00) \\
\cmidrule(lr){2-5}
 & 4 & PL-MoMS & 0.68 (0.52, 1.00) & 1.00 (0.96, 1.00) \\
 &  & CoRe-MoMS & 0.55 (0.45, 1.00) & 1.00 (1.00, 1.00) \\
 &  & DMH-MoMS (ref.) & 0.59 (0.45, 1.00) & 1.00 (1.00, 1.00) \\
\cmidrule(lr){2-5}
 & 8 & PL-MoMS & 0.82 (0.65, 1.00) & 1.00 (0.96, 1.00) \\
 &  & CoRe-MoMS & 0.73 (0.55, 1.00) & 1.00 (1.00, 1.00) \\
 &  & DMH-MoMS (ref.) & 0.73 (0.58, 1.00) & 1.00 (1.00, 1.00) \\
\midrule
15 & 2 & PL-MoMS & 0.52 (0.38, 0.80) & 0.98 (0.96, 1.00) \\
 &  & CoRe-MoMS & 0.42 (0.28, 0.80) & 1.00 (0.99, 1.00) \\
 &  & DMH-MoMS (ref.) & 0.43 (0.31, 0.80) & 1.00 (0.99, 1.00) \\
\cmidrule(lr){2-5}
 & 4 & PL-MoMS & 0.66 (0.49, 0.93) & 0.99 (0.96, 1.00) \\
 &  & CoRe-MoMS & 0.58 (0.39, 0.90) & 1.00 (1.00, 1.00) \\
 &  & DMH-MoMS (ref.) & 0.59 (0.41, 0.85) & 1.00 (0.99, 1.00) \\
\cmidrule(lr){2-5}
 & 8 & PL-MoMS & 0.77 (0.58, 1.00) & 0.99 (0.96, 1.00) \\
 &  & CoRe-MoMS & 0.69 (0.47, 1.00) & 1.00 (1.00, 1.00) \\
 &  & DMH-MoMS (ref.) & 0.69 (0.49, 1.00) & 1.00 (1.00, 1.00) \\
\midrule
20 & 2 & PL-MoMS & 0.51 (0.36, 0.89) & 0.98 (0.96, 0.99) \\
 &  & CoRe-MoMS & 0.40 (0.26, 0.80) & 1.00 (0.99, 1.00) \\
 &  & DMH-MoMS (ref.) & 0.41 (0.28, 0.80) & 1.00 (0.99, 1.00) \\
\cmidrule(lr){2-5}
 & 4 & PL-MoMS & 0.64 (0.46, 0.89) & 0.98 (0.96, 0.99) \\
 &  & CoRe-MoMS & 0.54 (0.35, 0.89) & 1.00 (0.99, 1.00) \\
 &  & DMH-MoMS (ref.) & 0.55 (0.36, 0.89) & 1.00 (0.99, 1.00) \\
\cmidrule(lr){2-5}
 & 8 & PL-MoMS & 0.73 (0.57, 0.96) & 0.99 (0.96, 0.99) \\
 &  & CoRe-MoMS & 0.64 (0.45, 0.95) & 1.00 (0.99, 1.00) \\
 &  & DMH-MoMS (ref.) & 0.64 (0.45, 0.95) & 1.00 (0.99, 1.00) \\
\bottomrule
\end{tabular}
\end{table}

\begin{figure}[tp]
\centering
\def\svgwidth{0.9\textwidth}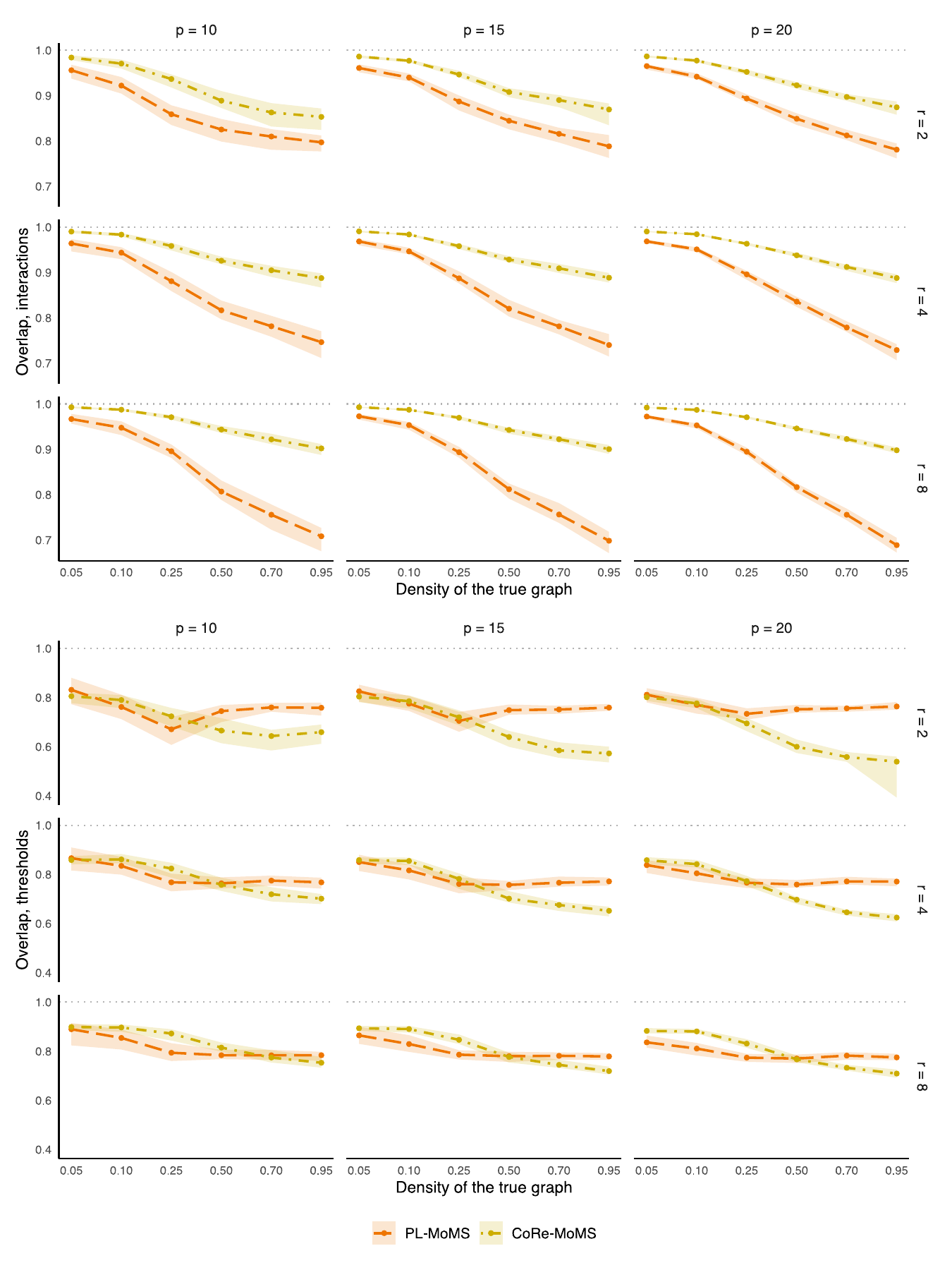
\caption{Overlapping index between the posterior of the sampler and that of \DMHM. \textit{Top}: interactions. \textit{Bottom}: thresholds. \textit{Lines}: median over the data sets, by density of the true graph. \textit{Bands}: first to third quartile. \textit{Columns}: number of variables $p$. \textit{Rows}: observations per parameter $r$. \textit{Dotted horizontal line}: perfect overlap.}
\label{fig:overlap}
\end{figure}

\paragraph{Overlap with the reference posterior.} The overlapping index compares the whole posterior of a parameter with that of the reference. We use the normalized version of the distribution-free index of \citet{Pastore2019}. Under edge selection, the posterior of an interaction is a point mass at zero with probability $1 - \rho$ and a continuous part with density $g$ and probability $\rho$, the inclusion probability. With $\rho^{\mathrm{ref}}$ and $g^{\mathrm{ref}}$ for the reference, the index is
\[
  \eta = \frac{\min(1 - \rho^{\mathrm{ref}}, 1 - \rho) + \int\min(\rho^{\mathrm{ref}} g^{\mathrm{ref}}, \rho\,g)\,d\theta}{\max(1 - \rho^{\mathrm{ref}}, 1 - \rho) + \int\max(\rho^{\mathrm{ref}} g^{\mathrm{ref}}, \rho\,g)\,d\theta}.
\]
The densities are kernel density estimates of the nonzero draws on a common grid, and a slab with fewer than ten draws under one of the two samplers counts as not overlapping. For a threshold, $\rho^{\mathrm{ref}} = \rho = 1$. Figure~\ref{fig:overlap} gives the index, averaged over the interactions (top) and over the thresholds (bottom). For the interactions, the overlap of both samplers decreases with the density of the true graph, and that of \PLM\ decreases faster. From the sparsest to the densest graphs, it goes from about $0.96$ to between $0.69$ and $0.80$ for \PLM, and from about $0.99$ to between $0.85$ and $0.90$ for \COREM. Pooled over densities, the overlap is $0.85$ to $0.87$ for \PLM\ and $0.92$ to $0.96$ for \COREM, and it increases with $r$ for \COREM. For the thresholds, the overlap is lower for both samplers. \COREM\ is below \PLM\ at $r = 2$ and above it at $r = 8$, and at $r = 4$ it is about equal to \PLM\ at $p = 10$ and below it at $p = 15$ and $20$.

\paragraph{Mixing.} Table~\ref{tab:efficiency-by-r} gives the run time and the effective samples per second, and Figure~\ref{fig:ess-per-second} shows the latter for the indicators and the interactions. The table also reports the ESS of the thresholds, averaged over all $3p$ thresholds. The ESS per second of the indicators, the interactions and the thresholds is highest for \PLM, then for \COREM, and lowest for \DMHM, in every condition. For the same number of iterations, the effective sample sizes of the indicators and the interactions under \COREM\ are about those of \DMHM\ or larger, so its advantage comes mainly from the shorter run time. \PLM\ gains both from its shorter run time and from larger effective sample sizes.
\begin{table}[t]
\centering
\footnotesize
\setlength{\tabcolsep}{3pt}
\caption{Computational efficiency of the samplers: run time in minutes and effective sample size (ESS) per second of the inclusion indicators ($\gamma$), the interactions ($\theta$) and the thresholds (thr.), with DMH-MoMS as a row of its own. The ESS of the indicators is averaged over the uncertain edges that switch at least once, that of the interactions over all $K$ interactions, and that of the thresholds over all $3p$ thresholds. All samplers run 15,500 burn-in and 20,000 kept iterations. Median over the data sets of each $(p, r)$ group, pooled over the six densities, with the first and third quartile in parentheses.}
\label{tab:efficiency-by-r}
\begin{tabular}{rrlcccc}
\toprule
$p$ & $r$ & Method & Time (min) & ESS/s, $\gamma$ & ESS/s, $\theta$ & ESS/s, thr. \\
\midrule
10 & 2 & DMH-MoMS & 38.6 (38.2, 39.0) & 0.48 (0.31, 0.66) & 2.82 (0.72, 4.95) & 0.61 (0.50, 0.89) \\
 &  & PL-MoMS & 0.9 (0.9, 0.9) & 91.00 (67.82, 118.50) & 185.84 (110.86, 269.37) & 38.00 (34.69, 44.30) \\
 &  & CoRe-MoMS & 3.7 (3.6, 3.8) & 5.10 (3.46, 7.11) & 28.09 (7.58, 54.41) & 5.60 (4.55, 9.32) \\
\cmidrule(lr){2-7}
 & 4 & DMH-MoMS & 77.1 (76.3, 77.9) & 0.28 (0.15, 0.39) & 1.51 (0.40, 2.71) & 0.39 (0.32, 0.54) \\
 &  & PL-MoMS & 1.7 (1.6, 1.8) & 46.48 (33.58, 62.32) & 104.46 (62.12, 146.72) & 22.26 (20.23, 25.76) \\
 &  & CoRe-MoMS & 7.3 (7.1, 7.6) & 2.85 (1.96, 4.17) & 15.79 (4.51, 30.43) & 4.12 (3.09, 6.11) \\
\cmidrule(lr){2-7}
 & 8 & DMH-MoMS & 155 (153, 156) & 0.11 (0.07, 0.17) & 0.74 (0.21, 1.44) & 0.24 (0.19, 0.30) \\
 &  & PL-MoMS & 3.3 (3.2, 3.5) & 20.71 (15.68, 27.48) & 52.12 (32.04, 76.47) & 12.03 (11.05, 13.69) \\
 &  & CoRe-MoMS & 14.8 (14.1, 15.5) & 1.22 (0.88, 1.85) & 7.41 (2.34, 16.01) & 2.37 (1.90, 3.40) \\
\midrule
15 & 2 & DMH-MoMS & 123 (122, 125) & 0.11 (0.05, 0.18) & 0.88 (0.16, 1.67) & 0.17 (0.14, 0.26) \\
 &  & PL-MoMS & 4.2 (3.9, 4.3) & 16.07 (9.99, 22.06) & 44.57 (22.02, 61.89) & 6.86 (6.29, 8.40) \\
 &  & CoRe-MoMS & 27.3 (25.7, 28.0) & 0.61 (0.42, 0.86) & 4.13 (1.04, 8.32) & 0.72 (0.59, 1.25) \\
\cmidrule(lr){2-7}
 & 4 & DMH-MoMS & 248 (245, 252) & 0.05 (0.02, 0.09) & 0.39 (0.09, 0.89) & 0.10 (0.08, 0.14) \\
 &  & PL-MoMS & 8.3 (7.7, 8.7) & 7.46 (4.65, 10.18) & 21.81 (11.15, 32.19) & 3.67 (3.31, 4.59) \\
 &  & CoRe-MoMS & 56.8 (52.5, 58.9) & 0.26 (0.17, 0.43) & 1.83 (0.53, 4.33) & 0.43 (0.34, 0.71) \\
\cmidrule(lr){2-7}
 & 8 & DMH-MoMS & 497 (491, 504) & 0.02 (0.01, 0.04) & 0.21 (0.04, 0.47) & 0.06 (0.05, 0.08) \\
 &  & PL-MoMS & 16.6 (15.4, 17.5) & 3.20 (1.98, 4.88) & 10.82 (5.27, 16.43) & 1.92 (1.73, 2.36) \\
 &  & CoRe-MoMS & 114 (106, 120) & 0.11 (0.07, 0.19) & 0.96 (0.28, 2.23) & 0.26 (0.20, 0.38) \\
\midrule
20 & 2 & DMH-MoMS & 284 (279, 287) & 0.05 (0.01, 0.08) & 0.36 (0.05, 0.75) & 0.07 (0.06, 0.10) \\
 &  & PL-MoMS & 12.4 (11.8, 13.2) & 4.43 (2.24, 6.84) & 14.99 (5.58, 21.02) & 1.97 (1.77, 2.42) \\
 &  & CoRe-MoMS & 114 (109, 121) & 0.14 (0.08, 0.20) & 1.02 (0.24, 2.02) & 0.16 (0.13, 0.27) \\
\cmidrule(lr){2-7}
 & 4 & DMH-MoMS & 569 (560, 576) & 0.02 (0.00, 0.04) & 0.16 (0.03, 0.40) & 0.04 (0.03, 0.06) \\
 &  & PL-MoMS & 25.0 (23.3, 27.0) & 1.94 (0.93, 3.22) & 7.26 (2.49, 10.89) & 1.05 (0.92, 1.32) \\
 &  & CoRe-MoMS & 230 (218, 249) & 0.06 (0.03, 0.10) & 0.51 (0.12, 1.08) & 0.10 (0.08, 0.16) \\
\cmidrule(lr){2-7}
 & 8 & DMH-MoMS & 1143 (1130, 1155) & 0.01 (0.00, 0.02) & 0.08 (0.02, 0.21) & 0.02 (0.02, 0.03) \\
 &  & PL-MoMS & 50.2 (46.3, 55.0) & 0.89 (0.46, 1.47) & 3.85 (1.33, 5.56) & 0.55 (0.46, 0.68) \\
 &  & CoRe-MoMS & 467 (434, 510) & 0.03 (0.01, 0.05) & 0.24 (0.06, 0.55) & 0.06 (0.04, 0.08) \\
\bottomrule
\end{tabular}
\end{table}

\section{Additional Results of the Empirical Application}
\label{app:application}

\paragraph{Convergence and decisions.} Table~\ref{tab:application-convergence} gives convergence diagnostics over the four chains of each sampler. Table~\ref{tab:application-decisions} lists the edges whose decision under \PLM\ or \COREM\ differs from that under the reference.

\begin{table}[t]
\centering
\footnotesize
\setlength{\tabcolsep}{3pt}
\caption{Empirical application: convergence over the four chains of each sampler. The range of an edge is its highest minus its lowest inclusion probability over the chains. We report the mean and the largest range over the edges, the number of edges with a range above $0.1$, the largest $\hat{R}$, the proportion of parameters with $\hat{R} > 1.01$ (thresholds and interactions), and the smallest effective sample size of an interaction and of a threshold, summed over the chains.}
\label{tab:application-convergence}
\begin{tabular}{lrrrrrrr}
\toprule
Method & Mean range & Max range & Range $> 0.1$ & Max $\hat{R}$ & $\hat{R} > 1.01$ & ESS, $\theta$ & ESS, $\mu$ \\
\midrule
PL-MoMS & 0.009 & 0.062 & 0 & 1.00 & 0.00 & 2101 & 4345 \\
CoRe-MoMS & 0.023 & 0.156 & 2 & 1.01 & 0.00 & 483 & 1772 \\
DMH-MoMS ($L = 50n$) & 0.030 & 0.301 & 13 & 1.05 & 0.07 & 217 & 1470 \\
DMH-MoMS ($L = 100n$) & 0.029 & 0.220 & 15 & 1.03 & 0.07 & 232 & 1627 \\
\bottomrule
\end{tabular}
\end{table}

\begin{table}[t]
\centering
\footnotesize
\setlength{\tabcolsep}{3pt}
\caption{Empirical application: edges whose decision in the median probability graph of PL-MoMS or CoRe-MoMS differs from that of the reference, with their inclusion probabilities, ordered by that of the reference.}
\label{tab:application-decisions}
\begin{tabular}{llrrr}
\toprule
Item & Item & DMH-MoMS & PL-MoMS & CoRe-MoMS \\
\midrule
15 Loss of energy & 2 Pessimism & 0.84 & 0.87 & 0.40 \\
18 Changes in appetite & 15 Loss of energy & 0.84 & 0.96 & 0.38 \\
9 Suicidal thoughts & 2 Pessimism & 0.79 & 0.95 & 0.43 \\
8 Self-criticalness & 5 Guilty feelings & 0.73 & 0.89 & 0.48 \\
4 Loss of pleasure & 1 Sadness & 0.72 & 0.99 & 0.34 \\
17 Irritability & 1 Sadness & 0.63 & 0.87 & 0.24 \\
7 Self-dislike & 6 Punishment feelings & 0.58 & 0.63 & 0.20 \\
18 Changes in appetite & 8 Self-criticalness & 0.52 & 0.48 & 0.27 \\
6 Punishment feelings & 3 Past failure & 0.51 & 0.88 & 0.46 \\
12 Loss of interest & 7 Self-dislike & 0.44 & 0.73 & 0.20 \\
13 Indecisiveness & 12 Loss of interest & 0.43 & 0.54 & 0.16 \\
14 Worthlessness & 9 Suicidal thoughts & 0.42 & 0.85 & 0.18 \\
14 Worthlessness & 6 Punishment feelings & 0.38 & 0.69 & 0.33 \\
20 Tiredness or fatigue & 14 Worthlessness & 0.35 & 1.00 & 0.16 \\
7 Self-dislike & 5 Guilty feelings & 0.32 & 0.66 & 0.27 \\
19 Concentration difficulty & 3 Past failure & 0.29 & 0.93 & 0.11 \\
13 Indecisiveness & 10 Crying & 0.26 & 0.73 & 0.24 \\
5 Guilty feelings & 3 Past failure & 0.26 & 0.56 & 0.20 \\
16 Changes in sleep & 10 Crying & 0.24 & 0.95 & 0.18 \\
21 Loss of interest in sex & 13 Indecisiveness & 0.24 & 0.70 & 0.27 \\
9 Suicidal thoughts & 1 Sadness & 0.24 & 0.24 & 0.52 \\
21 Loss of interest in sex & 20 Tiredness or fatigue & 0.23 & 0.24 & 0.55 \\
11 Agitation & 7 Self-dislike & 0.22 & 0.95 & 0.05 \\
11 Agitation & 2 Pessimism & 0.18 & 0.97 & 0.08 \\
17 Irritability & 13 Indecisiveness & 0.12 & 0.50 & 0.16 \\
7 Self-dislike & 2 Pessimism & 0.10 & 0.61 & 0.03 \\
14 Worthlessness & 11 Agitation & 0.08 & 0.75 & 0.02 \\
18 Changes in appetite & 9 Suicidal thoughts & 0.08 & 0.63 & 0.19 \\
17 Irritability & 3 Past failure & 0.06 & 0.85 & 0.03 \\
10 Crying & 9 Suicidal thoughts & 0.05 & 0.53 & 0.12 \\
20 Tiredness or fatigue & 9 Suicidal thoughts & 0.04 & 0.58 & 0.02 \\
15 Loss of energy & 10 Crying & 0.04 & 0.65 & 0.01 \\
\bottomrule
\end{tabular}
\end{table}

\begin{figure}[tp]
\centering
\def\svgwidth{\textwidth}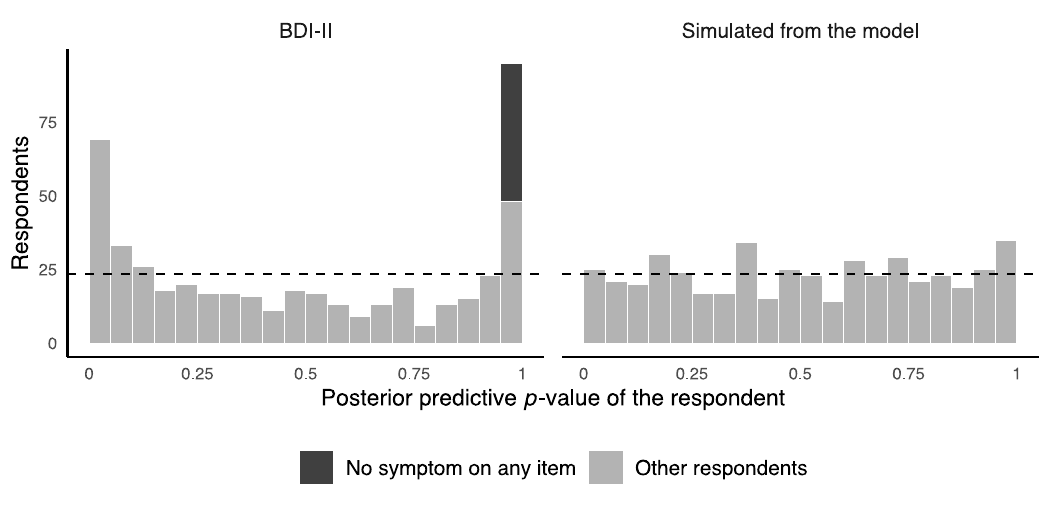
\caption{Model fit in the empirical application: posterior predictive $p$-values of the respondents. \textit{Left}: the $468$ respondents of the BDI-II. \textit{Right}: $468$ respondents simulated from the model. \textit{Dark gray}: respondents who report no symptom on any item. \textit{Dashed line}: expected number per bin for uniform $p$-values.}
\label{fig:application-fit}
\end{figure}

\paragraph{Model fit.} We take $200$ draws of the reference, evenly spaced over its four chains. For each draw, we simulate $1{,}000$ respondents with a Gibbs sampler, as independent chains of $5{,}000$ iterations from random starting states. The proportion of simulated respondents with a smaller probability than an observed respondent is averaged over the draws. As a control, we apply the same check to a data set simulated from the model, with the draws of \DMHM\ on that data set (Figure~\ref{fig:application-fit}).

\paragraph{Simulated-data check.} The data set has $468$ respondents, simulated from the model with the $41$ edges of the median probability graph of the reference, with its parameters set to their posterior mode given the responses to the BDI-II. We run \COREM\ and \DMHM\ with $L = 50\,n$ on it, two chains each, with the settings of the application. Over the $41$ interactions with a PIP above $0.1$ under both, the median SD ratio is $0.975$ (quartiles $0.955$ and $0.992$). The median SD ratio of the thresholds is $0.993$, and the mean absolute PIP difference over all edges is $0.007$.

\end{document}